\documentclass[preprintnumbers,article,amsmath,amssymb,floatfix,10pt,prd,onecolumn,superscriptaddress,nofootinbib]{revtex4-2}

\usepackage{titlesec}
\usepackage[toc]{appendix}
\usepackage{caption}
\titleformat*{\section}{\LARGE\bfseries}
\titleformat*{\subsection}{\Large\bfseries}
\titleformat*{\subsubsection}{\large\bfseries}
\titleformat*{\paragraph}{\large\bfseries}
\titleformat*{\subparagraph}{\large\bfseries}
\usepackage{bm}
\usepackage{amsfonts}
\usepackage{latexsym}
\usepackage[latin1]{inputenc}
\usepackage{graphicx}
\usepackage{amsmath}
\usepackage{palatino}
\usepackage{mathpazo}
\usepackage{textcomp}
\usepackage{float}
\usepackage{booktabs}
\usepackage{dcolumn}
\usepackage{ragged2e}
\usepackage{hyperref}
\hypersetup{colorlinks,citecolor=blue}
\hypersetup{colorlinks=true,linkcolor=blue,filecolor=magenta,urlcolor=blue}
\usepackage{amsthm}
\usepackage{xcolor}
\usepackage{orcidlink}
\usepackage{epsfig}
\usepackage{commath}
\usepackage{cancel, ulem}
\usepackage{subcaption}
\usepackage{caption}
\usepackage{multirow}
\newcommand{\be}{\begin{equation}}
\newcommand{\ee}{\end{equation}}
\newcommand{\bea}{\begin{eqnarray}}
\newcommand{\eea}{\end{eqnarray}}
\newcommand{\eeas}{\end{eqnarray*}}
\newcommand{\beas}{\begin{eqnarray*}}
\def\jnl@style{\it}
\def\aaref@jnl#1{{\jnl@style#1}}

\def\aaref@jnl#1{{\jnl@style#1}}

\def\aj{\aaref@jnl{AJ}}                   % Astronomical Journal
\def\apj{\aaref@jnl{ApJ}}                 % Astrophysical Journal
\def\apjl{\aaref@jnl{ApJ}}                % Astrophysical Journal, Letters
\def\apjs{\aaref@jnl{ApJS}}               % Astrophysical Journal, Supplement
\def\apss{\aaref@jnl{Ap\&SS}}             % Astrophysics and Space Science
\def\aap{\aaref@jnl{A\&A}}                % Astronomy and Astrophysics
\def\aapr{\aaref@jnl{A\&A~Rev.}}          % Astronomy and Astrophysics Reviews
\def\aaps{\aaref@jnl{A\&AS}}              % Astronomy and Astrophysics, Supplement
\def\mnras{\aaref@jnl{Mon.~Not.~Roy.~Astron.~Soc.}}             % Monthly Notices of the RAS
\def\prd{\aaref@jnl{Phys.~Rev.~D}}        % Physical Review D
\def\prc{\aaref@jnl{Phys.~Rev.~C}}  % Physical Review C
\def\prl{\aaref@jnl{Phys.~Rev.~Lett.}}    % Physical Review Letters
\def\qjras{\aaref@jnl{QJRAS}}             % Quarterly Journal of the RAS
\def\skytel{\aaref@jnl{S\&T}}             % Sky and Telescope
\def\ssr{\aaref@jnl{Space~Sci.~Rev.}}     % Space Science Reviews
\def\zap{\aaref@jnl{ZAp}}                 % Zeitschrift fuer Astrophysik
\def\nat{\aaref@jnl{Nature}}              % Nature
\def\aplett{\aaref@jnl{Astrophys.~Lett.}} % Astrophysics Letters
\def\apspr{\aaref@jnl{Astrophys.~Space~Phys.~Res.}} % Astrophysics Space Physics Research
\def\physrep{\aaref@jnl{Phys.~Rep.}}      % Physics Reports
\def\physscr{\aaref@jnl{Phys.~Scr}}       % Physica Scripta
\def\commat{\aaref@jnl{Comm.~Math.~Phys.}}              % Communications in Mathematical Physics
\def\science{\aaref@jnl{Science}}               % Science
\def\cqg{\aaref@jnl{Classical Quant.~Grav.}}            % Classical and Quantum Gravity
\def\jpcs{\aaref@jnl{JPCS}}                                     % Journal of Physics Conference Series
\def\ijmpd{\aaref@jnl{Int.~J.~Mod.~Phys.~D}}                    % International Journal of Modern Physics D
\def\grg{\aaref@jnl{Gen.~Relat.~Gravit.}}               % GR and Gravitation
\def\rpp{\aaref@jnl{Rep.~Prog.~Phys.}}          % Reports on Progress in Physics
\def\npa{\aaref@jnl{Nucl.~Phys.~A}}        % Nuclear Physics A
\def\lrr{\aaref@jnl{Living Rev.~Rel.}}                   % Living reviews in relativity
\def\jcap{\aaref@jnl{J.~Cosmology Astropart.~Phys.}}    % Journal of cosmology and astroparticle physics
\def\rmp{\aaref@jnl{Rev.~Mod.~Phys.}}   %Reviews of modern physics
\def\epjc{\aaref@jnl{Eur.~Phys.~J.~C}} 
\def\plb{\aaref@jnl{~Phy.~Lett.~B}} 
\def\mpla{\aaref@jnl{Mod.~Phy.~Lett.~A}} 
\def\arxiv{\aaref@jnl{arxiv.org}}

\allowdisplaybreaks[1]
\begin{document}

\title{Observational Constraints on a Generalized Weyl Extension of \(f(R)\) Gravity}

\author{N. S. Kavya\orcidlink{0000-0001-8561-130X}}
\email{kavya.samak.10@gmail.com}
\affiliation{Institute of Mathematical Sciences, Faculty of Science, Universiti Malaya, 50603 Kuala Lumpur, Malaysia}%

\author{L. Sudharani\orcidlink{0000-0002-0860-4584}}
\email{sudhaak2694@gmail.com, sudharanil@gmu.ac.in}
\affiliation{Department of Mathematics, GM University, Davangere 577006, Karnataka, India}%

\author{Avik De\orcidlink{0000-0001-6475-3085}}
\email{avikde@um.edu.my}
\affiliation{Institute of Mathematical Sciences, Faculty of Science, Universiti Malaya, 50603 Kuala Lumpur, Malaysia}%

\author{Tee-How Loo\orcidlink{0000-0003-4099-9843}}
\email{looth@um.edu.my}
\affiliation{Institute of Mathematical Sciences, Faculty of Science, Universiti Malaya, 50603 Kuala Lumpur, Malaysia}%

%\date{}

\begin{abstract}
We investigate the cosmological dynamics and observational viability of a generalized class of Weyl gravity model by adopting the functional forms $f(A)=\gamma+\alpha A$ and $h(A)=\beta/A$ for the Weyl-vector potential and derivative self-interaction, respectively. This specific combination provides a framework for examining how generalized Weyl-vector interactions influence the background expansion and inferred cosmological parameters. Solving the background Weyl-vector equation yields an algebraic relation between its temporal component and the Hubble parameter, leading to an effective matter density parameter and a degeneracy among the model parameters at the homogeneous background level. We constrain the model using cosmic chronometers, DESI Data Release 2 baryon acoustic oscillations, Pantheon+SH0ES and Union3.0 supernovae, and cosmic microwave background data. We examine the dataset dependence of cosmological parameter constraints and the tensions in the Hubble constant and sound horizon. We also compare the model with a restricted Weyl gravity scenario and $\Lambda$CDM using the Akaike and Bayesian information criteria. 
\\
\textbf{keywords:} Weyl geometry, Modified gravity, Weyl vector field,
Cosmological dynamics, Late-time cosmic acceleration,
Cosmological parameter constraints, Bayesian model selection
\end{abstract}

\maketitle
%\footnotetext{   }

\tableofcontents
\section{Introduction}\label{sec00}
The evolution of the Universe on cosmological scales is described within the Friedmann-Lema\^itreRobertson-Walker (FLRW) framework, which forms the basis of the standard cosmological model. Observations of Type Ia supernovae \citep{SupernovaSearchTeam:1998fmf,SupernovaCosmologyProject:1998vns,SupernovaSearchTeam:2004lze}, baryon acoustic oscillations (BAO) \citep{SDSS:2005xqv,SDSS:2009ocz}, galaxy redshift surveys \citep{Fedeli:2008fh}, large-scale structure (LSS) \citep{Koivisto:2005mm,Daniel:2008et,Nadathur:2020kvq}, and the cosmic microwave background radiation (CMBR) \citep{WMAP:2003elm} provide evidence for the accelerated expansion of the Universe. In the $\Lambda$CDM model, this acceleration is attributed to the cosmological constant $\Lambda$, which acts as a source of dark energy with a constant energy density and negative pressure. Although the model provides a successful description of a wide range of cosmological observations, the small observed value of $\Lambda$ remains difficult to reconcile with its theoretical interpretation in quantum field theory. This discrepancy, together with the absence of a compelling explanation for the physical origin of cosmic acceleration, motivates the investigation of gravitational theories beyond the standard framework.

One possibility is to modify the gravitational sector itself, allowing the observed expansion history to emerge from gravitational dynamics that differ from those of general relativity (GR). Along with the simplest extension of $f(R)$ gravity where $R$ is the Ricci scalar, such modifications can also be formulated in terms of alternate curvature-independent geometrical entities. For instance, $f(\mathbb Q)$ gravity extends the symmetric teleparallel formulation through a general function of the non-metricity scalar, whereas $f(\mathbb T)$ gravity generalizes teleparallel gravity through a function of the torsion scalar \citep{Jimenez:2019geometrical,Cai:2015emx,Bahamonde:2021gfp}. These approaches demonstrate how alternative geometrical formulations can provide distinct routes to modifying gravitational dynamics and investigating their cosmological implications.

A related approach is provided by Weyl geometry, in which the geometrical structure of spacetime is determined by both the metric and an independent contribution to the affine connection. In GR, the Levi--Civita connection is uniquely determined by the metric and satisfies both metric compatibility and vanishing torsion. Weyl geometry relaxes metric compatibility while retaining a torsion-free connection, with the departure from metric compatibility described by a Weyl vector field. Originally introduced by Hermann Weyl in an attempt to incorporate gauge invariance into spacetime geometry, this framework incorporates the vector field directly into the connection rather than introducing it as an independent field unrelated to the spacetime geometry. Its application to modified gravity therefore provides a geometrical framework for investigating the role of non-metricity in gravitational dynamics and cosmic evolution \cite{Kouniatalis:2024gnr}.
Under a Weyl transformation, the metric tensor and the Weyl vector transform according to
\begin{equation}
    g_{\mu\nu} \rightarrow B^{-2}(x)g_{\mu\nu},
    \qquad
    A_{\mu} \rightarrow A_{\mu}-\partial_{\mu}\ln B(x),
    \label{eq:weyl_transformations}
\end{equation}
where $B(x)$ is an arbitrary, non-vanishing function of spacetime coordinates. The corresponding Weyl connection is defined in terms of the Levi--Civita connection as
\begin{equation}
    \widetilde{\Gamma}^{\lambda}_{\mu\nu}
    =
    \Gamma^{\lambda}_{\mu\nu}
    -
    \left(
    A_{\mu}\delta^{\lambda}_{\nu}
    +A_{\nu}\delta^{\lambda}_{\mu}
    -A^{\lambda}g_{\mu\nu}
    \right),
    \label{eq:weyl_connection}
\end{equation}
where
\begin{equation}
    \Gamma^{\lambda}_{\mu\nu}
    =
    \frac{1}{2}g^{\lambda\rho}
    \left(
    \partial_{\mu}g_{\rho\nu}
    +\partial_{\nu}g_{\rho\mu}
    -\partial_{\rho}g_{\mu\nu}
    \right)
\end{equation}
is the usual Levi--Civita connection. The Weyl connection is symmetric in its lower indices, so its torsion vanishes. However, unlike the Levi--Civita connection, it is not compatible with the metric. The corresponding covariant derivative satisfies \cite{Weyl:1918pdp,Romero:2012hs,Wheeler:2018rjb}
\begin{equation}
    \widetilde{\nabla}_{\lambda}g_{\mu\nu}
    =2A_{\lambda}g_{\mu\nu},
    \label{eq:weyl_nonmetricity}
\end{equation}
which defines the non-metricity of Weyl geometry. Thus, the Weyl vector $A_{\mu}$ determines how the metric changes under parallel transport with respect to the Weyl connection. In this sense, the departure from Riemannian geometry is encoded directly in the connection rather than in a modification of the metric alone.

The curvature tensors associated with the Weyl connection are constructed in the usual manner, with the Levi--Civita connection replaced by $\widetilde{\Gamma}^{\lambda}_{\mu\nu}$. In particular, the Weyl Riemann tensor is \cite{Weyl:1918pdp,Romero:2012hs,Wheeler:2018rjb,Kouniatalis:2024gnr}
\begin{equation}
\begin{aligned}
    \widetilde{R}^{\lambda}{}_{\mu\rho\nu}
    ={}&
    \partial_{\rho}\widetilde{\Gamma}^{\lambda}_{\mu\nu}
    -\partial_{\nu}\widetilde{\Gamma}^{\lambda}_{\mu\rho}
   +\widetilde{\Gamma}^{\kappa}_{\mu\nu}
    \widetilde{\Gamma}^{\lambda}_{\kappa\rho}
    -\widetilde{\Gamma}^{\kappa}_{\mu\rho}
    \widetilde{\Gamma}^{\lambda}_{\kappa\nu}.
\end{aligned}
\label{eq:weyl_riemann}
\end{equation}
Contracting the curvature tensor gives the Weyl Ricci tensor and its scalar,
\begin{equation}
    \widetilde{R}_{\mu\nu}
    =\widetilde{R}^{\rho}{}_{\mu\rho\nu},
    \qquad
    \widetilde{R}=g^{\mu\nu}\widetilde{R}_{\mu\nu}.
    \label{eq:weyl_ricci}
\end{equation}
In $d$ spacetime dimensions, the Weyl Ricci scalar can be expressed in terms of the usual Ricci scalar and the Weyl vector as \cite{Weyl:1918pdp,Romero:2012hs,Wheeler:2018rjb}
\begin{equation}
    \widetilde{R}
    =
    R+2(d-1)\nabla_{\mu}A^{\mu}
    -(d-1)(d-2)A_{\mu}A^{\mu},
    \label{eq:weyl_ricci_scalar}
\end{equation}
where $\nabla_{\mu}$ denotes covariant differentiation with respect to the Levi--Civita connection. In four dimensions, this relation becomes
\begin{equation}
    \widetilde{R}
    =
    R+6\nabla_{\mu}A^{\mu}-6A_{\mu}A^{\mu}.
    \label{eq:weyl_ricci_scalar_4d}
\end{equation}
This expression makes the geometrical origin of the additional terms explicit: the Weyl Ricci scalar differs from its Riemannian counterpart through a divergence term and a quadratic contribution from the Weyl vector. Consequently, an action constructed from $\widetilde{R}$ can contain contributions associated with the Weyl field even when the Lagrangian is linear in the curvature scalar.

A further geometrical quantity is the field-strength tensor of the Weyl vector \cite{Weyl:1918pdp,Romero:2012hs,Wheeler:2018rjb},
\begin{equation}
    F_{\mu\nu}
    =\nabla_{\mu}A_{\nu}-\nabla_{\nu}A_{\mu}
    =\partial_{\mu}A_{\nu}-\partial_{\nu}A_{\mu}.
    \label{eq:weyl_field_strength}
\end{equation}
The equality follows from the symmetry of the Levi--Civita connection. This antisymmetric tensor can be used to construct a kinetic term for the Weyl field, allowing it to become dynamical rather than being determined solely by a constraint. More generally, the scalar $A\equiv A_{\mu}A^{\mu}$ permits the construction of additional potentials and self-interactions. These ingredients provide the basis for gravitational actions involving the Weyl Ricci scalar, the Weyl field strength, and arbitrary functions of the Weyl-vector invariant \cite{Kouniatalis:2024gnr}.

The distinction between Weyl geometry and the standard Riemannian description is therefore the role assigned to the connection and its non-metricity. Setting $A_{\mu}=0$ reduces the Weyl connection to the Levi--Civita connection and recovers the usual Riemannian curvature tensors. However, retaining the Weyl field and allowing it to contribute dynamically opens the possibility of modified gravitational field equations and additional cosmological degrees of freedom. This framework should not be confused with conformal Weyl gravity, which is constructed from the Weyl curvature tensor, or with theories formulated using a symmetric teleparallel connection. Here, the modification arises from the Weyl connection itself and the geometrical structures derived from it.

In this work, we investigate the cosmological viability of a generalized class of Weyl gravity model, following the construction of Kouniatalis and Saridakis~\cite{Kouniatalis:2024gnr}. We extend their choice of a constant potential by allowing it to depend linearly on the Weyl-vector invariant, so that the earlier model is recovered as a special case. On a spatially flat FLRW background, the Weyl-vector equation relates its temporal component directly to the Hubble parameter. This leads to an effective matter density parameter and a degeneracy among the model parameters at the homogeneous background level. We constrain the model using cosmic chronometers, DESI Data Release~2 baryon acoustic oscillations, the Pantheon+SH0ES and Union3.0 supernova compilations, and CMB data. We examine the dataset dependence of the inferred cosmological parameters, the late-time expansion history, and the tensions in the Hubble constant and the sound horizon. We also compare the model with a restricted Weyl gravity scenario and with $\Lambda$CDM using the Akaike and Bayesian information criteria.

The paper is organized as follows. Sec.~\ref{sec:classIII_background} presents the Weyl geometric framework and the cosmological background equations. Sec.~\ref{sec:generalized_functional_form} introduces the generalized functional forms and derives the modified Friedmann equation and the expansion history. Sec.~\ref{sec:data_section} describes the observational datasets used in the analysis. Sec.~\ref{sec: results_discuss} presents the results, including the parameter constraints and the model comparison. Sec.~\ref{sec:conclusion} contains our concluding remarks.

\section{Cosmology and the background expansion}
\label{sec:classIII_background}

The class of Weyl geometric theories extends $\Lambda$CDM with the vector sector through a derivative self-interaction of the Weyl vector. (See Class III of Ref. \cite{Kouniatalis:2024gnr}). The resulting theory retains the kinetic term of the vector field and allows its non-minimal derivative coupling to contribute to the cosmological
dynamics. The generalized Weyl geometric framework incorporates a direct coupling between the temporal component of the Weyl vector and the Hubble parameter through the derivative interaction. Consequently, the background expansion is governed by both the functional form of the vector potential and the derivative coupling, allowing the Weyl vector to influence the cosmological dynamics beyond its contribution through the potential alone \cite{Kouniatalis:2024gnr}.

The action of the generalized class is 
\begin{equation}
S =
\frac{1}{16\pi G}
\int d^4x\,\sqrt{-g}
\left[
\widetilde{R}
+f(A)
+h(A)A^\mu A^\nu\widetilde{\nabla}_{\mu}A_{\nu}
-\frac{1}{4}F_{\mu\nu}F^{\mu\nu}
\right]
+S_{\rm m},
\label{eq:action_classIII}
\end{equation}
where
\begin{equation}
A\equiv A_\mu A^\mu,
\qquad
F_{\mu\nu}=\nabla_\mu A_\nu-\nabla_\nu A_\mu.
\end{equation}
Here, $f(A)$ is a general function of the squared norm of the Weyl vector, while $h(A)$ controls its derivative self-interaction. The covariant derivative $\widetilde{\nabla}_{\mu}$ is constructed from the Weyl connection, whereas $\nabla_\mu$ denotes the Levi--Civita covariant derivative. These derivatives must be treated distinctly in the variation of the action and the subsequent derivation of the field equations. The interaction term involving $h(A)$ introduces an additional contribution to the gravitational dynamics, thereby extending the structure of the Weyl-vector interactions.

Variation of the action with respect to the metric gives
\begin{equation}
G^\mu{}_\nu
=
8\pi G T^\mu{}_\nu+K^\mu{}_\nu,
\label{eq:metric_field_classIII}
\end{equation}
where the effective geometrical contribution is \cite{Kouniatalis:2024gnr}
\begin{align}
K^\mu{}_\nu={}&
\frac{1}{2}F_{\nu\alpha}F^{\alpha\mu}
+\frac{1}{2}h(A)A^\alpha A^{(\mu}
\nabla_{\nu)}A_\alpha
\nonumber\\
&+\left[
3A-\frac{h(A)}{2}
\left(
A^2+A^\alpha A^\beta\nabla_\beta A_\alpha
\right)
+\frac{1}{4}\nabla_\beta A_\alpha F^{\beta\alpha}
-\frac{f(A)}{2}
\right]\delta^\mu{}_\nu
\nonumber\\
&+\frac{1}{2}A^\mu A_\nu
\left[
2f'(A)-12-h(A)\nabla_\lambda A^\lambda
+2A\left(2h(A)+Ah'(A)\right)
\right].
\label{eq:Kmunu_classIII}
\end{align}
A prime denotes differentiation with respect to $A$. Parentheses on indices denote symmetrization. The Weyl-vector equation, obtained by varying the action with respect to $A_\mu$, is
\begin{equation}\label{eq:weyl_covariant_classIII}
\nabla_\alpha F^{\alpha\mu}+h(A)A^\alpha\nabla^\mu A_\alpha
\nonumber
+A^\mu
\left[
2f'(A)-h(A)\nabla_\lambda A^\lambda-12
+2A\left(2h(A)+Ah'(A)\right)
\right]=0.
\end{equation}
Equations~\eqref{eq:metric_field_classIII} and \eqref{eq:weyl_covariant_classIII} determine the dynamics of the metric and the Weyl vector. Since the action is linear in the
Weyl-connection Ricci scalar and the additional vector interaction contains no higher than first derivatives of the vector field, the resulting field equations are of second order for this class of theories.

\subsection{Homogeneous and isotropic background}

To study the background expansion, we adopt the spatially flat Friedmann--Lema\^{i}tre--Robertson--Walker (FLRW) metric,
\begin{equation}
ds^2=-dt^2+a^2(t)\delta_{ij}\,dx^i dx^j,
\label{eq:FLRW_classIII}
\end{equation}
where $a(t)$ is the scale factor. The Hubble parameter is defined as
\begin{equation}
H(t)\equiv\frac{\dot a}{a},
\label{eq:H_def_classIII}
\end{equation}
with an overdot denoting differentiation with respect to cosmic time. For a homogeneous and isotropic matter source, the energy--momentum tensor takes the form
\begin{equation}
T^\mu{}_\nu=
\operatorname{diag}(-\rho_{\rm m},p_{\rm m},p_{\rm m},p_{\rm m}),
\label{eq:Tmunu_classIII}
\end{equation}
where $\rho_{\rm m}$ and $p_{\rm m}$ are the matter energy density and pressure, respectively.

The Weyl vector must respect the symmetries of the background \cite{Weyl:1918pdp,Romero:2012hs,Wheeler:2018rjb}. Consequently, we choose
\begin{equation}
A_\mu=(A_0(t),0,0,0).
\label{eq:Weyl_ansatz_classIII}
\end{equation}
For this configuration,
\begin{equation}
A=A_\mu A^\mu=-A_0^2,
\label{eq:A_background_classIII}
\end{equation}
where the minus sign follows from the metric signature $(-,+,+,+)$. Moreover, the field-strength tensor vanishes identically:
\begin{equation}
F_{\mu\nu}=0.
\label{eq:F_background_classIII}
\end{equation}
The Maxwell kinetic term therefore does not contribute explicitly to the homogeneous background equations. This does not mean that the vector kinetic term can be discarded from the full theory: it remains relevant for perturbations and for configurations away from the
homogeneous background.

Substituting Eqs.~\eqref{eq:FLRW_classIII}--\eqref{eq:F_background_classIII} into the Weyl-vector equation gives
\begin{equation}
A_0\left[
A_0h(A)(4A_0-3H)
-2A_0^4h'(A)
+12-2f'(A)
\right]=0.
\label{eq:A0_equation_classIII}
\end{equation}
This equation has two branches. The first is
\begin{equation}
A_0=0,
\label{eq:A0_zero_branch_classIII}
\end{equation}
which removes the background Weyl vector. The second branch is specified by
\begin{equation}
A_0h(A)(4A_0-3H)
-2A_0^4h'(A)+12-2f'(A)=0.
\label{eq:A0_nonzero_branch_classIII}
\end{equation}
For a non-vanishing Weyl vector, this relation couples $A_0$ to the Hubble parameter through $h(A)$ and its derivative. The potential function $f(A)$ enters through $f'(A)$. The non-trivial vector branch is therefore governed not by the potential alone but by the interplay between the vector potential and the derivative self-interaction, which jointly determine the background evolution of the Weyl vector.

The two independent gravitational equations reduce to
\begin{align}
H^2={}&\frac{8\pi G}{3}\rho_{\rm m}
+A_0^2
-\frac{1}{6}\Big[
3A_0^3h(A)(H-A_0)+f(A)+2A_0^6h'(A)+2A_0^2f'(A)
\Big],
\label{eq:friedmann1_classIII}
\end{align}
and
\begin{equation}
H^2+\dot H={}
-\frac{4\pi G}{3}(\rho_{\rm m}+3p_{\rm m})
-2A_0^2
\nonumber-\frac{1}{4}A_0^2
\left(2A_0^2+\dot A_0-A_0H\right)h(A)
\nonumber+\frac{1}{6}
\left[
-f(A)+A_0^6h'(A)+A_0^2f'(A)
\right].
\label{eq:friedmann2_classIII}
\end{equation}
These equations, together with the vector constraint \eqref{eq:A0_equation_classIII}, govern the background cosmology. They show that the expansion history is determined not only by the
matter content but also by the time-dependent Weyl vector and the functional forms of $f(A)$ and $h(A)$. In particular, the derivative coupling affects both the effective energy density in Eq.~\eqref{eq:friedmann1_classIII} and the effective pressure in Eq.~\eqref{eq:friedmann2_classIII}. A non-trivial Weyl-vector background can therefore produce an effective dark-energy component whose evolution differs from that of a cosmological constant.

It is useful to express the modified Friedmann equations in a form that can be compared directly with the standard cosmological equations. We define an effective geometrical energy density $\rho_{\rm DE}$ through
\begin{equation}
H^2=\frac{8\pi G}{3}
\left(\rho_{\rm m}+\rho_{\rm DE}\right),
\label{eq:friedmann_rhoDE_classIII}
\end{equation}
which, using Eq.~\eqref{eq:friedmann1_classIII}, gives
\begin{align}
\rho_{\rm DE}=\frac{3}{8\pi G}
\Bigg\{A_0^2-\frac{1}{6}\Big[
&3A_0^3h(A)(H-A_0)+f(A)
+2A_0^6h'(A)+2A_0^2f'(A)
\Big]\Bigg\}.
\label{eq:rhoDE_classIII}
\end{align}
Similarly, comparison of Eq.~\eqref{eq:friedmann2_classIII} with the acceleration equation yields
\begin{equation}
p_{\rm DE}=\frac{1}{16\pi G}
\left[
A_0^4h(A)+f(A)+6A_0^2
+A_0^2h(A)\dot A_0
\right].
\label{eq:pDE_classIII}
\end{equation}
The effective equation-of-state parameter is then
\begin{equation}
w_{\rm DE}\equiv\frac{p_{\rm DE}}{\rho_{\rm DE}}.
\label{eq:wDE_classIII}
\end{equation}
In this representation, the additional terms arising from Weyl geometry are collected into an effective fluid. This is a rewriting of the gravitational field equations rather than the introduction of a new matter component. The effective density and pressure are
functions of $H$, $A_0$, $\dot A_0$, and the chosen functions $f(A)$ and $h(A)$. Depending on these choices, the effective equation of state can evolve with redshift and need not remain at the cosmological-constant value $w_{\rm DE}=-1$.

Assuming that matter is minimally coupled and covariantly conserved, its background conservation equation is
\begin{equation}
\dot\rho_{\rm m}+3H(\rho_{\rm m}+p_{\rm m})=0.
\label{eq:matter_conservation_classIII}
\end{equation}
The effective-fluid representation then implies
\begin{equation}
\dot\rho_{\rm DE}
+3H(\rho_{\rm DE}+p_{\rm DE})=0.
\label{eq:DE_conservation_classIII}
\end{equation}
This relation follows from the modified Einstein equations together with the matter conservation law. It expresses the conservation of the effective geometrical sector at the background level.

\subsection{Special cases.}

The hierarchy of theories is obtained by progressively removing
terms from the action. Setting
\begin{equation}
h(A)=0
\label{eq:classII_limit}
\end{equation}
eliminates the derivative self-interaction and reduces the action to
\begin{equation}
S_{\rm II}=
\frac{1}{16\pi G}
\int d^4x\,\sqrt{-g}
\left[
\widetilde R+f(A)-\frac14F_{\mu\nu}F^{\mu\nu}
\right]+S_{\rm m},
\label{eq:action_classII_limit}.
\end{equation}
 In the homogeneous background,
Eq.~\eqref{eq:A0_equation_classIII} becomes
\begin{equation}
A_0\left[12-2f'(A)\right]=0.
\label{eq:A0_classII}
\end{equation}
The non-zero branch therefore requires
\begin{equation}
f'(A)=6,
\qquad
f(A)=6A+C,
\label{eq:f_classII_solution}
\end{equation}
where $C$ is a constant. Substituting this solution into the
background equations gives the standard $\Lambda$CDM expansion
with an effective cosmological constant
\begin{equation}
\Lambda_{\rm eff}=-\frac{C}{2},
\label{eq:Lambda_eff_classII}
\end{equation}
as shown in the original construction
\cite{Kouniatalis:2024gnr}. The other branch, $A_0=0$, removes
the background Weyl vector and gives the general-relativistic
background when no additional constant contribution is retained.

A subclass is recovered at the action level by removing both the
potential and the vector kinetic term from the action \eqref{eq:action_classIII},
in addition to setting:
\begin{equation}
f(A)=0,\qquad h(A)=0,\qquad
-\frac14F_{\mu\nu}F^{\mu\nu}\ \longrightarrow\ 0.
\label{eq:classI_limit}
\end{equation}
The action becomes
\begin{equation}
S_{\rm I}=
\frac{1}{16\pi G}
\int d^4x\,\sqrt{-g}\,\widetilde R+S_{\rm m}.
\label{eq:action_classI_limit}
\end{equation}
Variation with respect to the Weyl vector then imposes
\begin{equation}
A_\mu=0,
\label{eq:A_zero_classI}
\end{equation}
so that the Weyl connection reduces to the Levi--Civita connection
and the theory recovers GR. In particular, the
background expansion obeys
\begin{equation}
H^2=\frac{8\pi G}{3}\rho_{\rm m},
\qquad
\dot H+H^2=-\frac{4\pi G}{3}
(\rho_{\rm m}+3p_{\rm m}),
\label{eq:GR_friedmann_classI}
\end{equation}
for a spatially flat universe without a cosmological constant.

It is worth distinguishing an action-level reduction from a
background-level simplification. Since $F_{\mu\nu}=0$ for the
homogeneous ansatz \eqref{eq:Weyl_ansatz_classIII}, the Maxwell term
does not appear explicitly in the background Friedmann equations.
Consequently, setting $h(A)=f(A)=0$ makes the homogeneous vector
equation select $A_0=0$ on this background. However, the Maxwell
term remains part of the full action \eqref{eq:action_classIII} and can affect
inhomogeneous perturbations. Thus this choice reproduces the
general-relativistic background, but it is not, by itself, identical
to the subclass at the level of the full theory.

The three classes therefore form a useful hierarchy. Later action gives GR, setting $h(A)=0$ admits an effective cosmological
constant through a restricted vector potential, and \eqref{eq:action_classIII}
introduces an additional derivative interaction that allows a
dynamical geometrical contribution to the late-time expansion.
For the analysis pursued here, \eqref{eq:action_classIII} is the relevant case
because its background evolution is not fixed solely by a constant
effective cosmological term. Instead, it depends on the coupled
evolution of $H$ and $A_0$, with the functions $f(A)$ and $h(A)$
determining the resulting expansion history.

\section{Generalized functional form}
\label{sec:generalized_functional_form}

The background equations derived above allow for a broad class of
cosmological solutions, depending on the functional forms of
$f(A)$ and $h(A)$. In the specific example studied by
Kouniatalis and Saridakis~\cite{Kouniatalis:2024gnr}, the
potential is taken to be constant, whereas the derivative
self-interaction is inversely proportional to the squared norm of
the Weyl vector. We extend this choice by allowing the potential
to depend linearly on $A$. Accordingly, we consider
\begin{equation}
h(A)=\frac{\beta}{A},
\label{eq:h_model}
\end{equation}
and
\begin{equation}
f(A)=\gamma+\alpha A,
\label{eq:f_model}
\end{equation}
where $\alpha$, $\beta$, and $\gamma$ are constants. The parameter
$\alpha$ controls the linear dependence of the potential on the
Weyl-vector invariant, while $\beta$ determines the strength of
the derivative interaction. The constant $\gamma$ contributes
an additive term to the gravitational action and therefore enters
the background equations in the same way as a constant geometrical
energy-density contribution. Setting $\alpha=0$ recovers the
specific functional choice examined in
Ref.~\cite{Kouniatalis:2024gnr}.

For the homogeneous and isotropic background, the Weyl vector is
taken to be
\begin{equation}
A_\mu=(A_0(t),0,0,0),
\end{equation}
so that
\begin{equation}
A=A_\mu A^\mu=-A_0^2.
\label{eq:A_background_generalized}
\end{equation}
The functions in Eqs.~\eqref{eq:h_model} and \eqref{eq:f_model}
then take the form
\begin{equation}
h(A)=-\frac{\beta}{A_0^2},
\qquad
h'(A)=-\frac{\beta}{A_0^4},
\qquad
f'(A)=\alpha,
\label{eq:functions_derivatives_generalized}
\end{equation}
and
\begin{equation}
f(A)=\gamma-\alpha A_0^2.
\label{eq:f_background_generalized}
\end{equation}
Here, a prime denotes differentiation with respect to $A$. The inverse-power form of $h(A)$ is well defined on the non-vanishing-vector branch, $A_0\neq0$. The branch $A_0=0$
must therefore be considered separately rather than obtained by direct substitution into these expressions.

The Weyl-vector equation on the FLRW background is
\begin{equation}
A_0\left[
A_0h(A)(4A_0-3H)
-2A_0^4h'(A)
+12-2f'(A)
\right]=0.
\label{eq:weyl_FLRW_constraint}
\end{equation}
It admits the trivial branch $A_0=0$ and a non-trivial branch
satisfying
\begin{equation}
A_0h(A)(4A_0-3H)
-2A_0^4h'(A)
+12-2f'(A)=0.
\label{eq:weyl_nonzero_branch}
\end{equation}
Substituting Eq.~\eqref{eq:functions_derivatives_generalized}
into this relation gives
\begin{align}
&-\frac{\beta}{A_0}(4A_0-3H)
+2\beta+12-2\alpha=0
\nonumber\\
&\hspace{1cm}\Longrightarrow\quad
\frac{3\beta H}{A_0}
+2(6-\alpha-\beta)=0.
\label{eq:weyl_constraint_substituted}
\end{align}
For $\beta\neq0$ and $\alpha+\beta\neq6$, the non-zero branch
therefore yields
\begin{equation}
A_0=
\frac{3\beta}{2(\alpha+\beta-6)}H.
\label{eq:A0_solution}
\end{equation}
It is convenient to introduce the dimensionless combination
\begin{equation}
\lambda\equiv
\frac{3\beta}{2(\alpha+\beta-6)},
\label{eq:lambda_definition}
\end{equation}
in terms of which the Weyl-vector amplitude is proportional to
the Hubble parameter:
\begin{equation}
A_0=\lambda H.
\label{eq:A0_lambda}
\end{equation}
This relation is a consequence of the background vector equation
for the chosen functions; it is not an independent ansatz for the
time evolution of the Weyl field. In particular, the temporal
component of the vector follows the expansion rate, with the
proportionality fixed by $\alpha$ and $\beta$.

The solution in Eq.~\eqref{eq:A0_solution} is valid for the
generic non-zero branch with $\beta\neq0$ and
$\alpha+\beta\neq6$. The case $\beta=0$ must be treated separately:
the inverse-power interaction is then absent, and the vector
constraint reduces to $A_0(12-2\alpha)=0$. Likewise,
$\alpha+\beta=6$ cannot be handled by dividing to obtain
Eq.~\eqref{eq:A0_solution}; the original constraint must be
examined directly. These exceptional cases are not described by
the generic proportionality relation.

In the limit $\alpha=0$, one obtains
\begin{equation}
A_0=\frac{3\beta}{2(\beta-6)}H,
\label{eq:A0_original_model}
\end{equation}
which is the non-zero-branch solution of the specific model
considered in Ref.~\cite{Kouniatalis:2024gnr}, for
$\beta\neq0,6$. The additional parameter $\alpha$ therefore
extends the background dynamics through the Weyl-vector
constraint itself, rather than entering only as an additive
constant in the Friedmann equation.

\subsubsection{Modified Friedmann equation}
\label{sec:modified_friedmann_generalized}

For a spatially flat FLRW background, the modified first Friedmann
equation is
\begin{align}
H^2={}&\frac{8\pi G}{3}\rho_{\rm m}+A_0^2
\nonumber\\
&-\frac{1}{6}\left[
3A_0^3h(A)(H-A_0)
+f(A)
+2A_0^6h'(A)
+2A_0^2f'(A)
\right].
\label{eq:friedmann_classIII}
\end{align}
The individual terms can be evaluated using
Eqs.~\eqref{eq:functions_derivatives_generalized} and
\eqref{eq:f_background_generalized}. The derivative interaction
contributes
\begin{align}
3A_0^3h(A)(H-A_0)
&=-3\beta A_0(H-A_0)
\nonumber\\
&=-3\beta A_0H+3\beta A_0^2,
\label{eq:term_h_generalized}
\end{align}
whereas the derivative of $h(A)$ gives
\begin{equation}
2A_0^6h'(A)=-2\beta A_0^2.
\label{eq:term_hprime_generalized}
\end{equation}
The potential and its derivative yield
\begin{equation}
f(A)=\gamma-\alpha A_0^2,
\qquad
2A_0^2f'(A)=2\alpha A_0^2.
\label{eq:terms_f_generalized}
\end{equation}
Combining these contributions, the expression in square brackets
in Eq.~\eqref{eq:friedmann_classIII} becomes
\begin{align}
\mathcal{B}
&=-3\beta A_0H
+\left(3\beta-\alpha-2\beta+2\alpha\right)A_0^2
+\gamma
\nonumber\\
&=-3\beta A_0H+(\alpha+\beta)A_0^2+\gamma.
\label{eq:bracket_B}
\end{align}
Consequently, the modified first Friedmann equation takes the form
\begin{equation}
H^2=\frac{8\pi G}{3}\rho_{\rm m}
+\left(1-\frac{\alpha+\beta}{6}\right)A_0^2
+\frac{\beta}{2}A_0H-\frac{\gamma}{6}.
\label{eq:friedmann_intermediate}
\end{equation}
The modified background dynamics are now expressed in terms of
the matter density, the Hubble parameter, and the Weyl-vector
amplitude. The remaining vector dependence can be eliminated by
using Eq.~\eqref{eq:A0_lambda}.

Substituting $A_0=\lambda H$ into
Eq.~\eqref{eq:friedmann_intermediate}, we obtain
\begin{equation}
\left[
1-\left(1-\frac{\alpha+\beta}{6}\right)\lambda^2
-\frac{\beta\lambda}{2}
\right]H^2
=\frac{8\pi G}{3}\rho_{\rm m}-\frac{\gamma}{6}.
\label{eq:friedmann_lambda}
\end{equation}
Defining the coefficient of the geometrical contribution by
\begin{equation}
D(\alpha,\beta)\equiv
1-\left(1-\frac{\alpha+\beta}{6}\right)
\frac{9\beta^2}{4(\alpha+\beta-6)^2}
-\frac{3\beta^2}{4(\alpha+\beta-6)},
\label{eq:D_unsimplified}
\end{equation}
and using $\lambda$ from Eq.~\eqref{eq:lambda_definition},
the expression simplifies to
\begin{equation}
D(\alpha,\beta)
=1-\frac{3\beta^2}{8(\alpha+\beta-6)}.
\label{eq:D_definition}
\end{equation}
The modified Friedmann equation can thus be written compactly as
\begin{equation}
D(\alpha,\beta)H^2
=\frac{8\pi G}{3}\rho_{\rm m}-\frac{\gamma}{6}.
\label{eq:modified_friedmann_final}
\end{equation}
This equation is the principal background relation for the
generalized model. The parameters $\alpha$ and $\beta$ enter
through the single combination $D(\alpha,\beta)$, while $\gamma$
provides the constant contribution. At the homogeneous level,
the model therefore modifies the coefficient relating the
expansion rate to the matter density and includes a constant
geometrical term. This form also makes clear that the three
parameters do not enter independently in the background
Friedmann equation after the Weyl-vector constraint has been
imposed.

The generic expression above presupposes $D(\alpha,\beta)\neq0$.
If $D=0$, Eq.~\eqref{eq:modified_friedmann_final} instead imposes
a constraint on $\rho_{\rm m}$ and $\gamma$ and cannot be
rearranged into the usual expression for $H^2$. Such parameter
values should therefore be excluded from a standard background
likelihood analysis unless the corresponding degenerate case is
studied separately.

\subsubsection{Expansion history}
\label{sec:expansion_history_generalized}

We now derive the expansion history in terms of redshift. For
minimally coupled pressureless matter, covariant conservation
gives
\begin{equation}
\dot{\rho}_{\rm m}+3H\rho_{\rm m}=0.
\label{eq:matter_conservation_generalized}
\end{equation}
Using $1+z=a^{-1}$, with the present scale factor normalized to
$a_0=1$, the matter density evolves as
\begin{equation}
\rho_{\rm m}(z)=\rho_{{\rm m}0}(1+z)^3.
\label{eq:matter_density}
\end{equation}
We introduce the present-day matter density parameter
\begin{equation}
\Omega_{{\rm m}0}\equiv
\frac{8\pi G\rho_{{\rm m}0}}{3H_0^2},
\label{eq:Omega_m0}
\end{equation}
where $H_0=H(z=0)$. Substituting Eq.~\eqref{eq:matter_density}
into Eq.~\eqref{eq:modified_friedmann_final} gives
\begin{equation}
D H^2(z)=H_0^2\Omega_{{\rm m}0}(1+z)^3-\frac{\gamma}{6}.
\label{eq:H2z_before_normalization}
\end{equation}
For $D\neq0$, the dimensional Hubble function is consequently
\begin{equation}
H^2(z)=\frac{
H_0^2\Omega_{{\rm m}0}(1+z)^3-\gamma/6
}{
D(\alpha,\beta)
}.
\label{eq:H2z_dimensional}
\end{equation}
The expansion history is thus determined by the matter-density
term and a constant contribution, with the effect of the
derivative interaction encoded in $D(\alpha,\beta)$. Although
the resulting redshift dependence has the same matter-plus-
constant structure as the standard cosmological background,
the coefficient of the matter term is determined by the
parameters of the Weyl sector. The similarity of the functional
form alone does not imply that the fitted cosmological
parameters or the underlying gravitational theory coincide
with those of $\Lambda$CDM.

The present-day normalization condition $H(0)=H_0$ requires
\begin{equation}
D H_0^2=H_0^2\Omega_{{\rm m}0}-\frac{\gamma}{6}.
\label{eq:present_normalization}
\end{equation}
Solving for the constant parameter gives
\begin{equation}
\gamma=6H_0^2\left(\Omega_{{\rm m}0}-D\right),
\label{eq:gamma_normalization_intermediate}
\end{equation}
or, after inserting Eq.~\eqref{eq:D_definition},
\begin{equation}
\frac{\gamma}{H_0^2}
=6\left[
\Omega_{{\rm m}0}-1+
\frac{3\beta^2}{8(\alpha+\beta-6)}
\right].
\label{eq:gamma_normalization}
\end{equation}
Thus $\gamma$ is fixed by the present-day normalization once
$H_0$, $\Omega_{{\rm m}0}$, $\alpha$, and $\beta$ are specified.
It need not be sampled as an independent parameter in the
background analysis.

Eliminating $\gamma$ from
Eq.~\eqref{eq:H2z_before_normalization} gives the normalized
expansion history directly:
\begin{equation}
\frac{H^2(z)}{H_0^2}
=1+\frac{\Omega_{{\rm m}0}}{D(\alpha,\beta)}
\left[(1+z)^3-1\right].
\label{eq:E2z_generalized}
\end{equation}
Writing $E(z)\equiv H(z)/H_0$, we obtain
\begin{equation}
E(z)=
\left\{
1+\frac{\Omega_{{\rm m}0}}{
1-\dfrac{3\beta^2}{8(\alpha+\beta-6)}
}
\left[(1+z)^3-1\right]
\right\}^{1/2}.
\label{eq:Ez_generalized}
\end{equation}
The physical branch corresponds to the positive square root
for an expanding universe. The parameters must be restricted
to a domain in which the expression under the square root
remains non-negative over the redshift range of interest.
The generic solution also excludes the singular parameter
surfaces identified above.

Equation~\eqref{eq:Ez_generalized} is particularly useful for
observational analysis because it satisfies $E(0)=1$ by
construction and removes the additive constant $\gamma$ from
the set of independent background parameters. For this
functional choice, the background likelihood therefore
constrains the matter density and the combination
$D(\alpha,\beta)$, rather than independently measuring
$\alpha$ and $\beta$ through the expansion history alone.
Additional information, for example from perturbations or
other observables sensitive to the Weyl-vector sector, may be
required to distinguish parameter combinations that produce
the same background expansion.
%%%%%%%%%%%%%%%%%%%%%%%%%%

%%%%%%%%%%%%%%%%%%%%%%%%%%%%%%%%%%%%%%%

\begin{figure}
    \centering
    \includegraphics[width=0.85\linewidth]{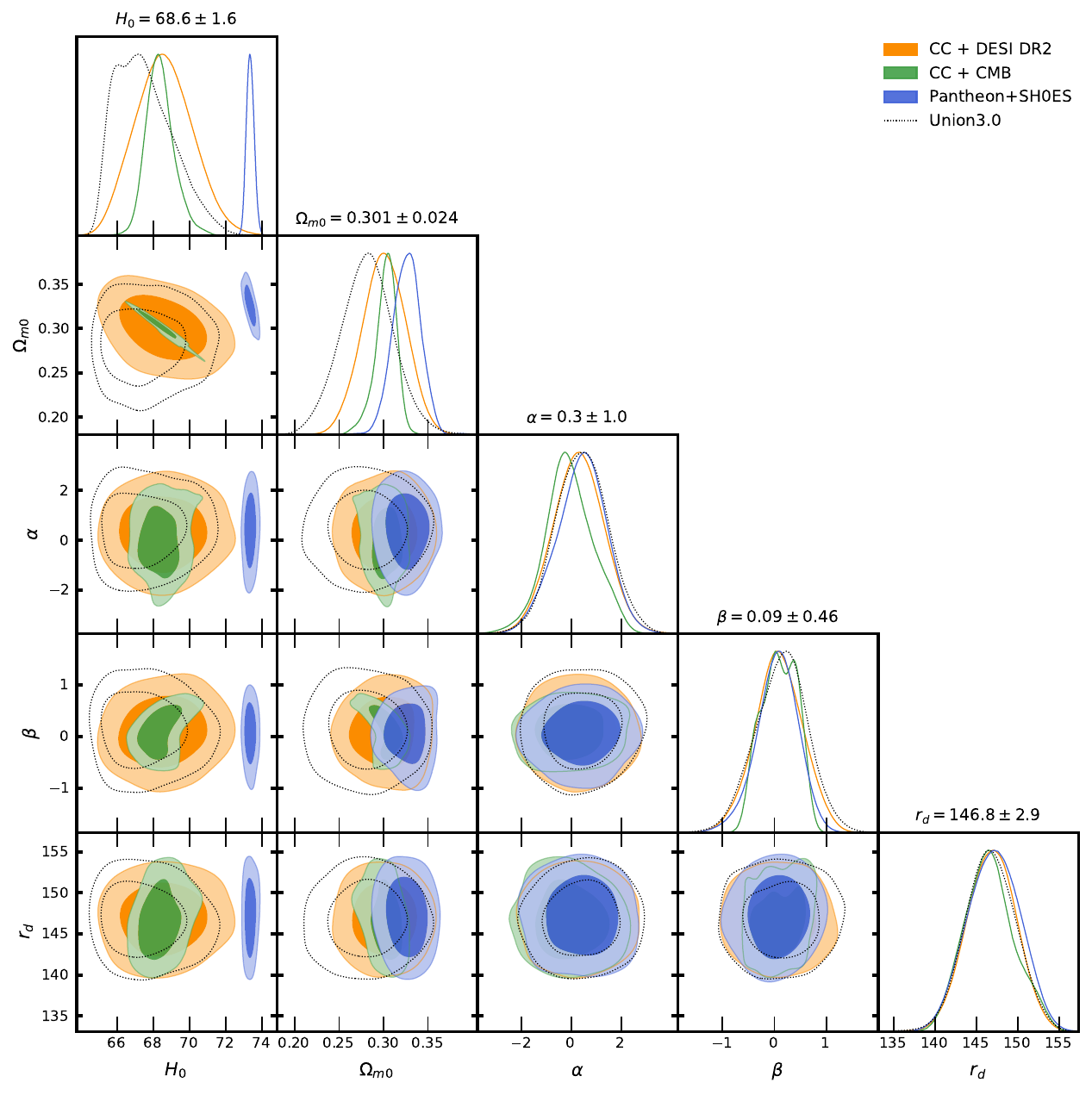}
    \caption{Joint posterior distributions and marginalized constraints on $H_0$, $\Omega_{\mathrm{m}0}$, $\alpha$, $\beta$, and $r_d$ for the four observational dataset combinations. The contours show the $1\sigma$ and $2\sigma$ confidence regions, while the diagonal panels display the marginalized posterior distributions.}
    \label{fig:contour}
\end{figure}

\section{Data Section}\label{sec:data_section}
The observational data underpinning this study comprise DESI DR2, Cosmic Chronometers, Type Ia supernova compilations (Pantheon+SH0ES and Union3), and CMB measurements, each outlined below.

\subsection{DESI DR2}
Baryon Acoustic Oscillations (BAO) serve as a standard ruler for reconstructing the expansion history, since they are tied to the sound horizon at the drag epoch, $r_d$. Measuring the transverse comoving distance $D_M(z)$ and the radial distance $D_H(z)=c/H(z)$, or alternatively the angle-averaged distance $D_V$, enables tight constraints on cosmological models.

For the BAO analysis we adopt the DESI Data Release 2 (DR2) measurements, which draw on several tracers spanning roughly $0.3 \lesssim z \lesssim 2.3$ \cite{DESI:2025zgx}. The tracers and their effective redshifts are: BGS ($z_{\rm eff}=0.295$), LRG ($z_{\rm eff}=0.510,\,0.706$), ELG ($z_{\rm eff}=0.934,\,1.321$), QSO ($z_{\rm eff}=1.484$), and the Lyman-$\alpha$ forest ($z_{\rm eff}=2.330$) \cite{DESI:2025zgx}. In the baseline analysis, the LRG and ELG samples are merged over the range $0.8<z<1.1$.

The DR2 release supplies a single isotropic $D_V/r_d$ value (from BGS) together with six correlated pairs $(D_M/r_d,\,D_H/r_d)$, giving a total of 13 data points. The theoretical prediction at each redshift is therefore
\[
y_{\rm th}(z_i,\Theta)=
\begin{cases}
D_V(z_i,\Theta)/r_d(\Theta), & \text{BGS},\\[4pt]
\{D_M(z_i,\Theta)/r_d(\Theta),\,D_H(z_i,\Theta)/r_d(\Theta)\}, & \text{remaining tracers}.
\end{cases}
\]
The BAO term in the likelihood is evaluated with the full DESI DR2 covariance matrix $\mathbf{C}_{\rm BAO}$ \cite{DESI:2024uvr}:
\[
\chi^2_{\rm DESI\,BAO}
=\bigl(\mathbf{y}_{\rm obs}-\mathbf{y}_{\rm th}(\Theta)\bigr)^T
\mathbf{C}_{\rm BAO}^{-1}
\bigl(\mathbf{y}_{\rm obs}-\mathbf{y}_{\rm th}(\Theta)\bigr).
\]

 \subsection{Hubble Rate Data}
To trace the expansion history of the Universe directly, we employ Observational Hubble Data (OHD), commonly known as cosmic chronometers (CC). These data yield model-independent determinations of the Hubble parameter $H(z)$ at a range of redshifts. The method is built on passively evolving galaxies, namely massive, early-type systems that assembled their stars at high redshift and have undergone little or no star formation since. Measuring the differential age $\Delta t$ between two such galaxies separated by a small redshift interval $\Delta z$ gives the Hubble rate through
$$
H(z) = - (1+z)^{-1} \frac{dz}{dt},
$$
a relation first proposed in \cite{Jimenez:2001gg}.
Since this approach does not depend on integrated quantities such as the luminosity distance, it offers a more direct probe of the cosmic expansion. We adopt the latest compilation of 34 OHD points gathered from a number of independent works \cite{Borghi:2021rft, Moresco:2015cya,Moresco:2012jh,Moresco:2016mzx,Paul:2016yjo,Simon:2004tf,Tomasetti:2023kek}. These data, listed in Table~II of~\cite{Carloni:2024zpl}, span the redshift interval $z \in [0.07, 1.965]$ and constitute one of the most comprehensive CC samples presently available.

The OHD are incorporated into the analysis via a Gaussian chi-squared likelihood. The corresponding log-likelihood reads
\begin{equation*}
    \ln\mathcal{L}_{OHD} = -\frac{1}{2} \sum_{i=1}^{34}
    \left\{
    \left[\frac{H_i - H(z_i)}{\sigma_{H_i}}\right]^2 + \ln(2\pi\sigma_{H_i}^2)
    \right\},
\end{equation*}
where $H_i$ denotes the observed Hubble value with total uncertainty $\sigma_{H_i}$, and $H(z_i)$ is the corresponding theoretical prediction. In line with earlier studies \cite{Muccino:2022rnd,Alfano:2025fyq, Carloni:2024zpl}, each $\sigma_{H_i}$ is taken to include the statistical and systematic contributions added in quadrature.

\subsection{Type Ia Supernovae (SNe Ia)}
Type Ia supernovae (SNe Ia) rank among the most dependable probes of cosmic expansion. Their intrinsic luminosities can be standardized through corrections based on light-curve shape and color, which makes them effective standardizable candles and permits accurate determinations of the luminosity distance $d_L$ as a function of redshift $z$. The resulting distance redshift relation traces the expansion history directly, and is therefore crucial for testing dark energy scenarios, holographic models included. Here we employ two of the most recent and comprehensive SNe Ia compilations: Pantheon+SH0ES and the binned Union3 sample.

\subsubsection{Pantheon+SH0ES Compilation}
The Pantheon+ compilation, paired with the SH0ES (Supernovae, $H_0$, for the Equation of State of Dark Energy) calibration, represents a significant advance in supernova cosmology \cite{Scolnic:2021amr, Brout:2022vxf}. The sample comprises 1701 light curves from 1550 distinct SNe Ia, covering $z \in [0.001, 2.26]$. A particular strength of this dataset is the inclusion of 77 SNe Ia in host galaxies with Cepheid-based distances. These objects supply an absolute calibration that ties the supernova magnitude scale directly to $H_0$, thereby lifting the usual degeneracy between $H_0$ and the absolute magnitude $M$.

To constrain the model parameters $\Theta$, we minimize a $\chi^2$ statistic constructed from the distance modulus $\mu_i = m_{B,i} - M$, in which $m_{B,i}$ is the corrected apparent magnitude and $M$ the fiducial absolute magnitude. The model-predicted distance modulus takes the form
$$
\mu_{\text{th}}(z_i, \Theta) = 5 \log_{10}\!\left[\frac{d_L(z_i, \Theta)}{\text{Mpc}}\right] + 25.
$$
The associated $\chi^2$ function is
$$
\chi^2_{\text{PN+SH0ES}} = 
\Delta \boldsymbol{\mu}^T \cdot 
\mathbf{C}_{\text{stat+sys}}^{-1} \cdot 
\Delta \boldsymbol{\mu},
$$
with $\Delta \boldsymbol{\mu}$ denoting the vector of differences between the observed and predicted distance moduli.
For SNe Ia located in Cepheid-calibrated hosts, the residuals are defined differently so as to incorporate the Cepheid information \cite{Brout:2022vxf}:
$$
\Delta \mu_i = 
\begin{cases} 
\mu_i - \mu_i^{\text{Ceph}}, & \text{if SN } i \text{ is in a Cepheid host}, \\[4pt]
\mu_i - \mu_{\text{th}}(z_i, \Theta), & \text{otherwise}.
\end{cases}
$$
Here $\mu_i^{\text{Ceph}}$ is the distance modulus calibrated with Cepheids, and $\mathbf{C}_{\text{stat+sys}}$ is the complete covariance matrix containing both statistical and systematic errors, which encode calibration effects, light-curve modeling, peculiar velocities, and potential astrophysical biases \cite{Scolnic:2021amr}. Since the Cepheid calibration removes the $M$--$H_0$ degeneracy, the absolute magnitude $M$ is normally handled as a free nuisance parameter and fitted together with the cosmological parameters $\Theta$.

\subsubsection{Union3.0 Data}
The Union3.0 compilation comprises 2087 cosmologically usable Type Ia supernovae collected from 24 surveys, extending over the redshift range $z \in [0.01, 2.26]$ \cite{Rubin:2023jdq}. The analysis relies on the updated SALT3 light-curve fitter combined with the UNITY1.5 Bayesian framework, which simultaneously models supernova populations, standardization relations, selection effects, and systematic uncertainties. While the complete UNITY1.5 analysis operates on individual supernovae, a condensed data product is also provided: 22 binned distance modulus measurements ($\mu_{\text{bin},k}$) intended for frequentist $\chi^2$ analyses \cite{Rubin:2023jdq}.
To constrain the cosmological parameters, we confront the model prediction at each effective redshift bin ($z_k$) with the corresponding binned measurement. This yields the $\chi^2$ function
$$
\chi^2_{\text{Union3.0,bin}} = 
\sum_{k,l=1}^{22} 
(\mu_{\text{bin},k} - \mu_{\text{th}}(z_k, \Theta))
(\mathbf{C}_{\text{Union3.0,bin}}^{-1})_{kl}
(\mu_{\text{bin},l} - \mu_{\text{th}}(z_l, \Theta)),
$$
in which $\mu_{\text{th}}(z_k, \Theta)$ is the distance modulus predicted by the model at $z_k$. The $22 \times 22$ covariance matrix $\mathbf{C}_{\text{Union3,bin}}$ is obtained from the full UNITY1.5 posterior samples and accounts for statistical and systematic uncertainties as well as their correlations between redshift bins (see Sect.~5.2.1 of \cite{Rubin:2023jdq}).
As with other supernova analyses, a nuisance parameter tied to the absolute magnitude, denoted $\Delta \mathcal{M}_B$ in Eq.~(22) of \cite{Rubin:2023jdq}, is marginalized over in the fit. This compressed binned form offers a practical route to incorporate the cosmological information of the Union3+UNITY1.5 sample into standard $\chi^2$-based analyses, avoiding the computational expense of the full likelihood.

\subsection{CMB data}
To constrain the cosmological parameters, we include Cosmic Microwave Background (CMB) information from the final Planck 2018 data release \cite{Planck:2018vyg} in the form of compressed distance priors, which capture the information from the CMB most relevant for late-time dark energy studies. Following the methodology of \cite{Wang:2007mza}, the CMB contribution to the likelihood is built from the shift parameters
\begin{equation}
R \equiv \sqrt{\Omega_m H_0^2}\,\frac{r(z_*)}{c}, \qquad
\ell_a \equiv \pi \frac{r(z_*)}{r_s(z_*)},
\end{equation}
where $r(z_*)$ is the comoving distance to the photon-decoupling surface and $r_s(z_*)$ is the comoving sound horizon at decoupling. Together with the baryon density $\omega_b = \Omega_b h^2$ and the scalar spectral index $n_s$, these parameters form a compressed data vector that efficiently summarizes how CMB observations constrain dark energy.

The comoving sound horizon at redshift $z$ is
\begin{equation}
r_s(z) = \frac{c}{H_0}\int_{z}^{\infty} \frac{c_s(z')}{E(z')}\,dz'
= \frac{c}{H_0}\int_{0}^{a} \frac{da'}{a'^2 E(z')}\,\frac{1}{\sqrt{3\left(1+\bar{R}_b a'\right)}},
\end{equation}
where $\bar{R}_b = \dfrac{3\rho_b}{4\rho_\gamma} \approx 31500\,\omega_b \left(\dfrac{T_{\rm CMB}}{2.7\,\mathrm{K}}\right)^{-4}$, and the sound speed is $c_s = 1/\sqrt{3(1+\bar{R}_b a)}$. The normalized Hubble function $E(z) = H(z)/H_0$ must include the radiation contribution at early times. The radiation density parameter is fixed by
\begin{equation}
\Omega_r = \frac{\Omega_m}{1+z_{\rm eq}}, \qquad
z_{\rm eq} = 2.5\times 10^{4}\,\omega_m \left(\frac{T_{\rm CMB}}{2.7\,\mathrm{K}}\right)^{-4},
\end{equation}
with $\omega_m = \Omega_m h^2$. The decoupling redshift $z_*$ is obtained from the fitting formula
\begin{equation}
z_* = 1048\left[1 + 0.00124\,\omega_b^{-0.738}\right]\left[1 + g_1 \omega_m^{g_2}\right],
\end{equation}
where
\begin{equation}
g_1 = \frac{0.0783\,\omega_b^{-0.238}}{1 + 39.5\,\omega_b^{0.763}}, \qquad
g_2 = \frac{0.560}{1 + 21.1\,\omega_b^{1.81}}.
\end{equation}
Throughout this work we adopt $T_{\rm CMB} = 2.7255\,\mathrm{K}$.

To bring the Planck data into our analysis, we use the compressed data vector $\vec{v} = (R, \ell_a, \omega_b, n_s)^T$ and its covariance matrix $\mathbf{C}_v$. For a spatially flat Universe, the observed vector and covariance matrix are
\begin{equation}
\vec{v}_{\rm flat} =
\begin{pmatrix}
1.74963 \\ 301.80845 \\ 0.02237 \\ 0.96484
\end{pmatrix},
\qquad
\mathbf{C}_v^{\rm flat} = 10^{-8} \times \mathbf{C}_{\rm cov}^{\rm flat},
\end{equation}
with
\begin{equation}
\mathbf{C}_{\rm cov}^{\rm flat} =
\begin{pmatrix}
1598.9554 & 17112.007 & -36.311179 & -1122.4683 \\
17112.007 & 81208.45 & -494.79813 & -11925.120 \\
-36.311179 & -494.79813 & 2.1242182 & 23.779841 \\
-1122.4683 & -11925.120 & 23.779841 & 1725.4040
\end{pmatrix}.
\end{equation}
The CMB likelihood is taken to be Gaussian in these distance priors:
\begin{equation}
\mathcal{L}_{\rm CMB} \propto \exp\!\left[-\frac{1}{2}\,
(\vec{v}_{\rm th} - \vec{v}_{\rm obs})^T\, \mathbf{C}_v^{-1}\,
(\vec{v}_{\rm th} - \vec{v}_{\rm obs})\right],
\end{equation}
where $\vec{v}_{\rm th}$ denotes the theoretical shift parameters for a given model, while $\vec{v}_{\rm obs}$ and $\mathbf{C}_v$ are the observed values and covariance matrix from Planck. We deliberately avoid the full CMB dataset and likelihood, so that our results remain independent of the assumptions of the standard $\Lambda$CDM framework that are typically built into full CMB analyses. The distance priors instead act as a compressed summary of the data and are widely used to constrain alternative cosmological models, including those beyond GR. This approach allows meaningful comparisons while remaining compatible with a broad class of models.

\begin{figure}
    \centering
    \includegraphics[width=0.48\linewidth]{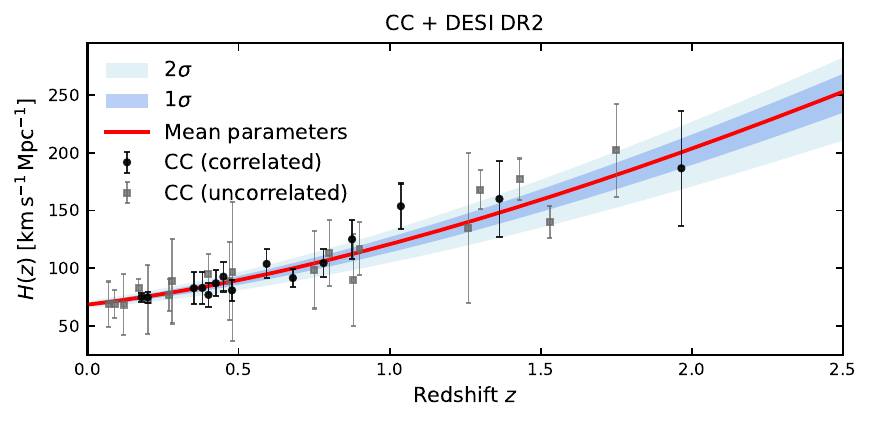}
    \includegraphics[width=0.48\linewidth]{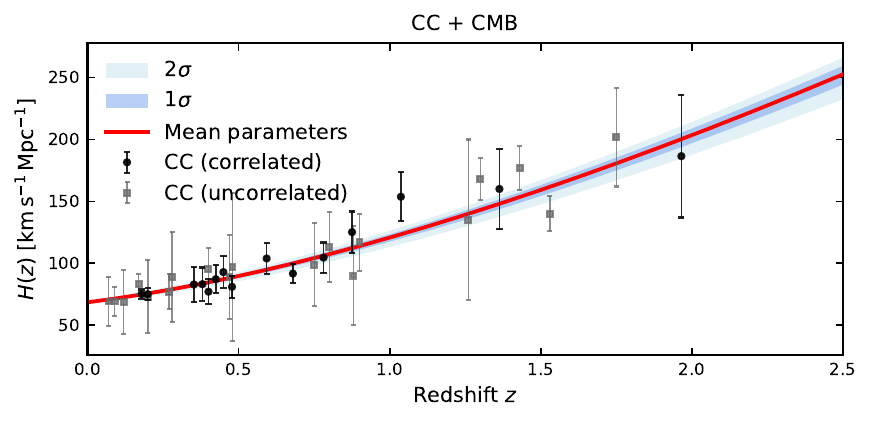}\\
    \includegraphics[width=0.48\linewidth]{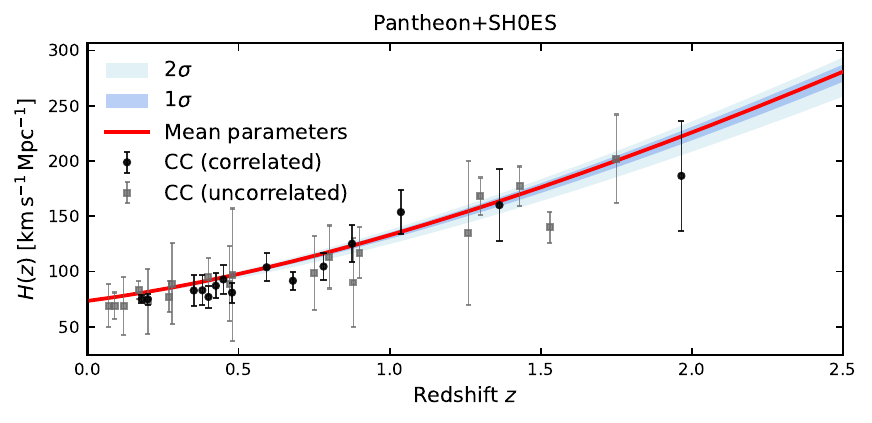}
    \includegraphics[width=0.48\linewidth]{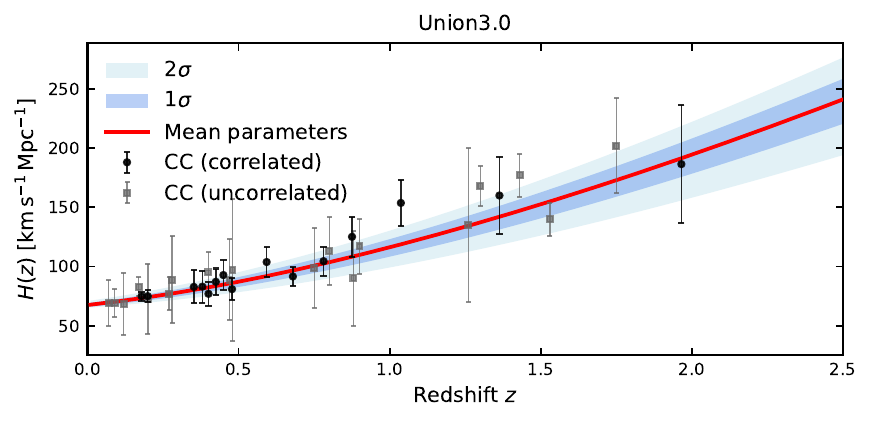}
    \caption{Reconstructed $H(z)$ for four dataset combinations. The red curves show the mean expansion histories, with shaded $1\sigma$ and $2\sigma$ confidence regions. CC measurements are shown with error bars.}
    \label{fig:H}
\end{figure}

\begin{figure}
    \centering
    \includegraphics[width=0.48\linewidth]{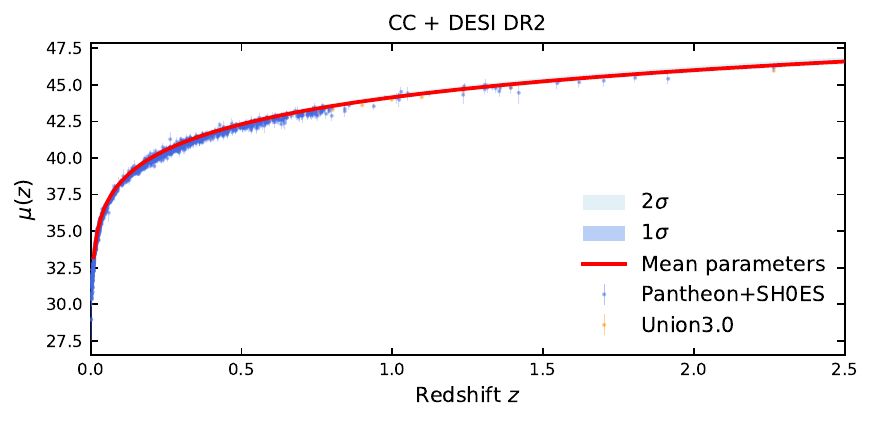}
    \includegraphics[width=0.48\linewidth]{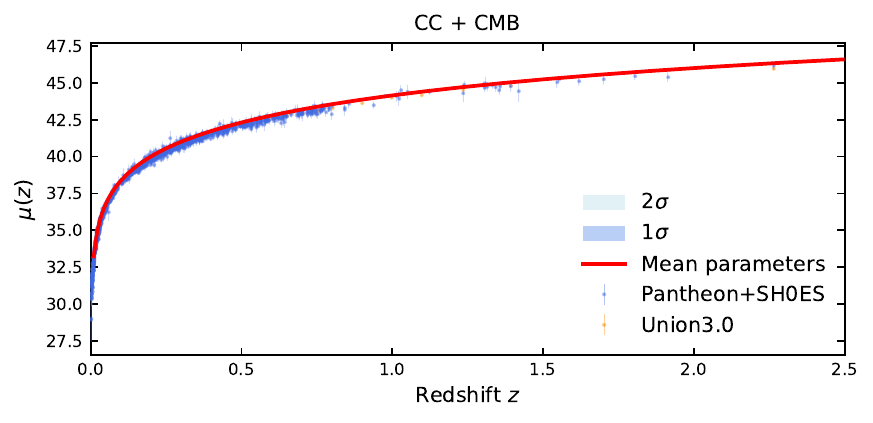}\\
    \includegraphics[width=0.48\linewidth]{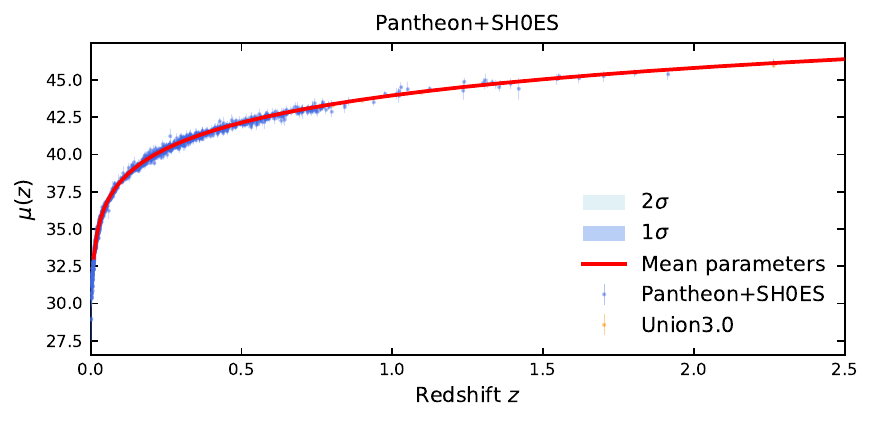}
    \includegraphics[width=0.48\linewidth]{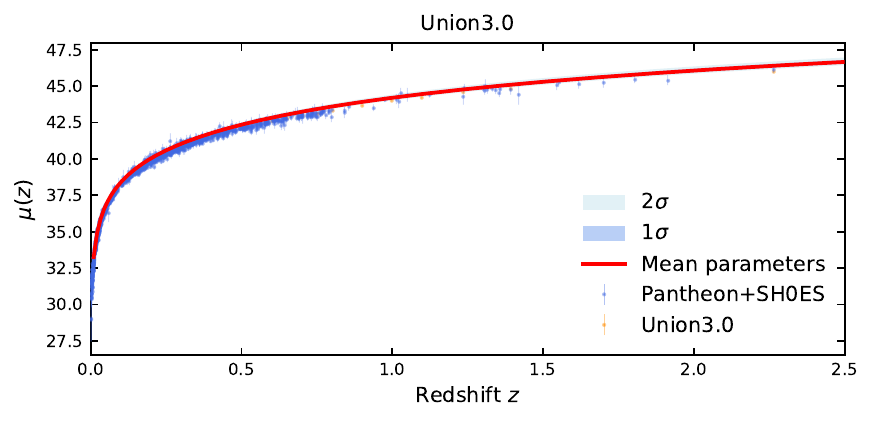}
    \caption{Distance modulus $\mu(z)$ for the four dataset combinations. Red curves show the mean model predictions, with shaded $1\sigma$ and $2\sigma$ confidence regions; supernova measurements from Pantheon+SH0ES and Union3.0 are also shown.}
    \label{fig:mu}
\end{figure}

\begin{figure}
    \centering
    \includegraphics[width=0.46\linewidth]{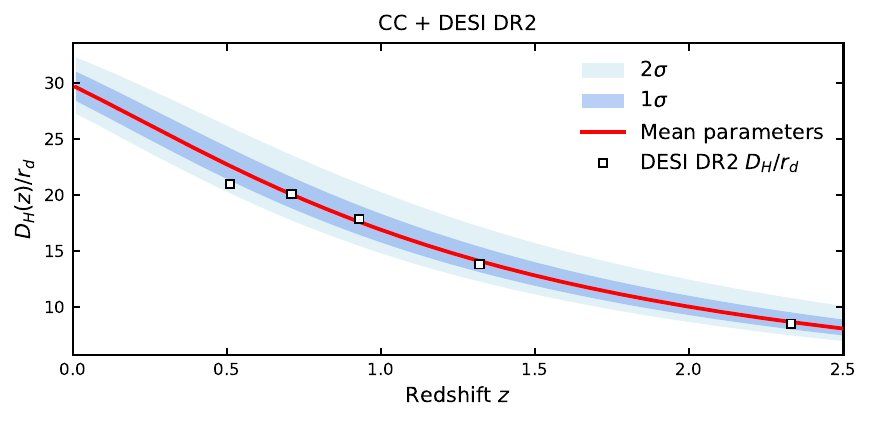}
    \includegraphics[width=0.46\linewidth]{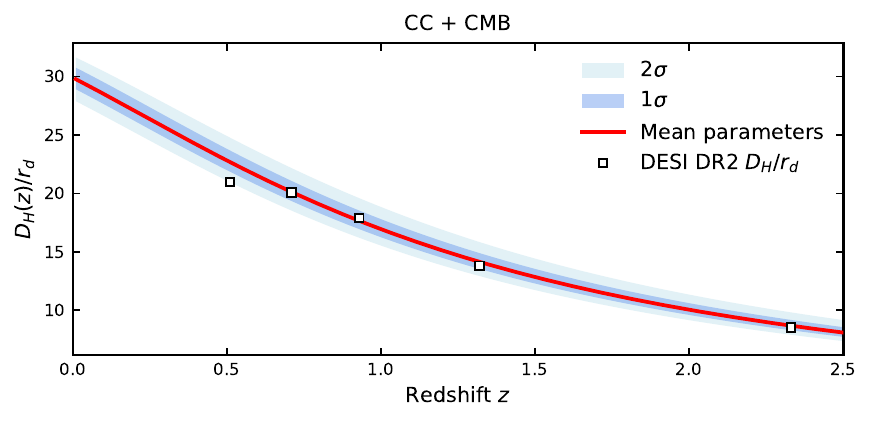}\\
    \includegraphics[width=0.46\linewidth]{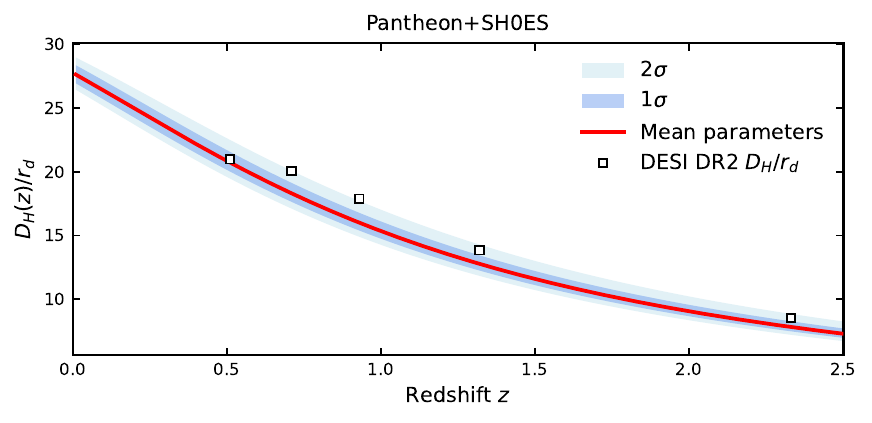}
    \includegraphics[width=0.46\linewidth]{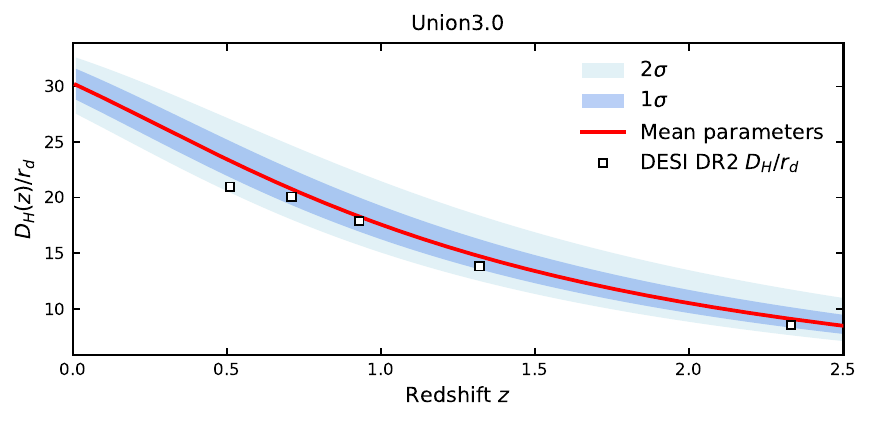}\\
    \includegraphics[width=0.46\linewidth]{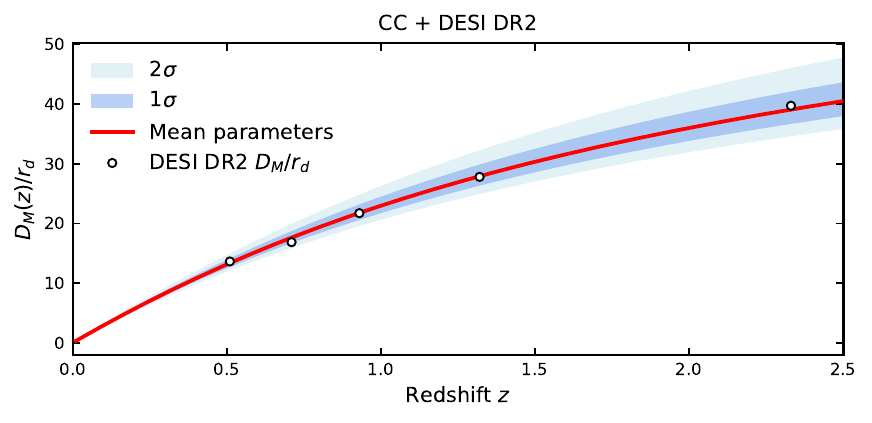}
    \includegraphics[width=0.46\linewidth]{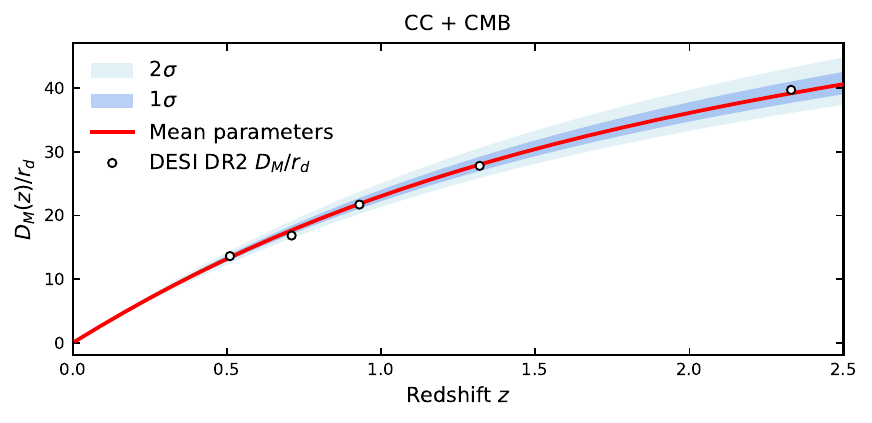}\\
    \includegraphics[width=0.46\linewidth]{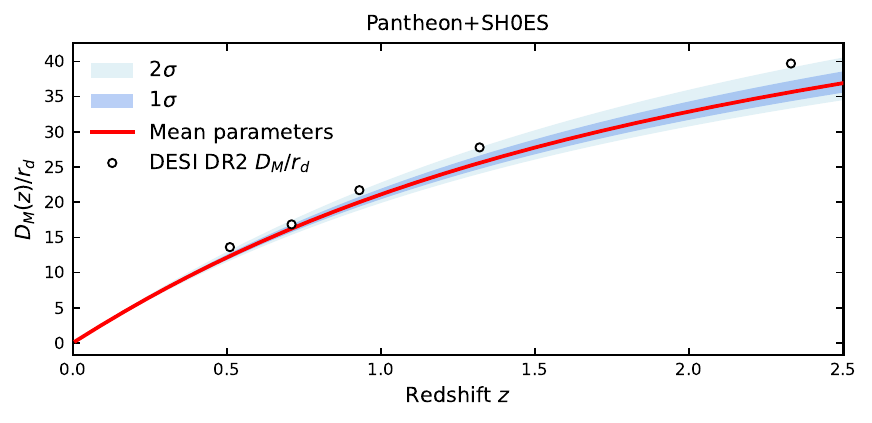}
    \includegraphics[width=0.46\linewidth]{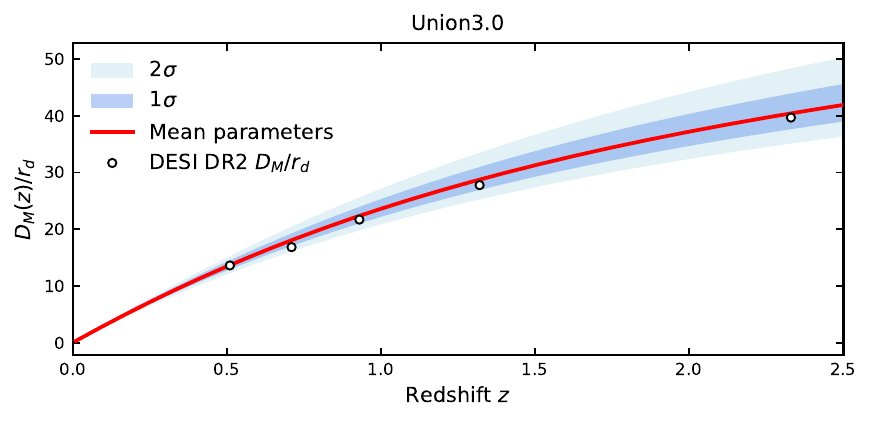}\\
    \includegraphics[width=0.46\linewidth]{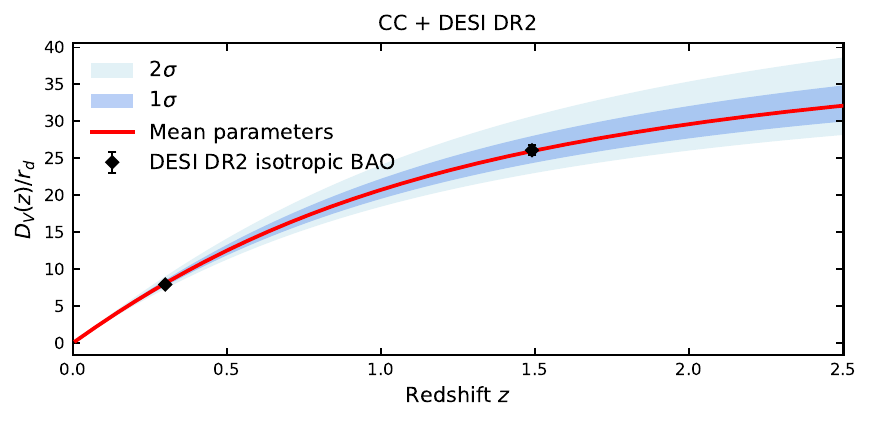}
    \includegraphics[width=0.46\linewidth]{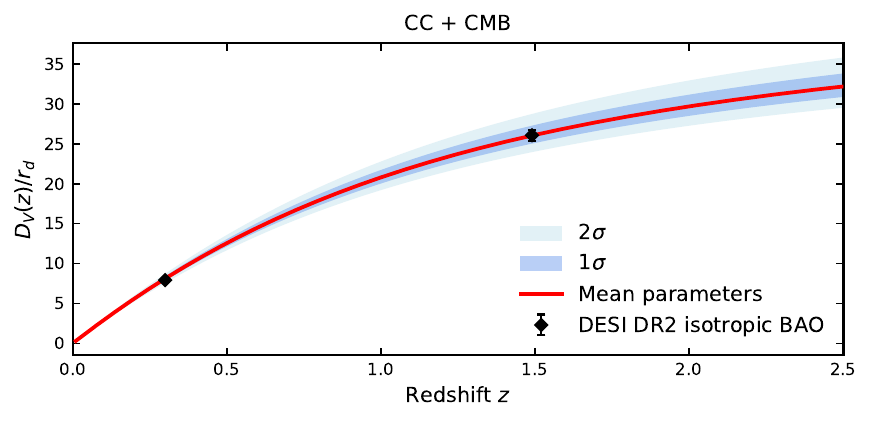}\\
    \includegraphics[width=0.46\linewidth]{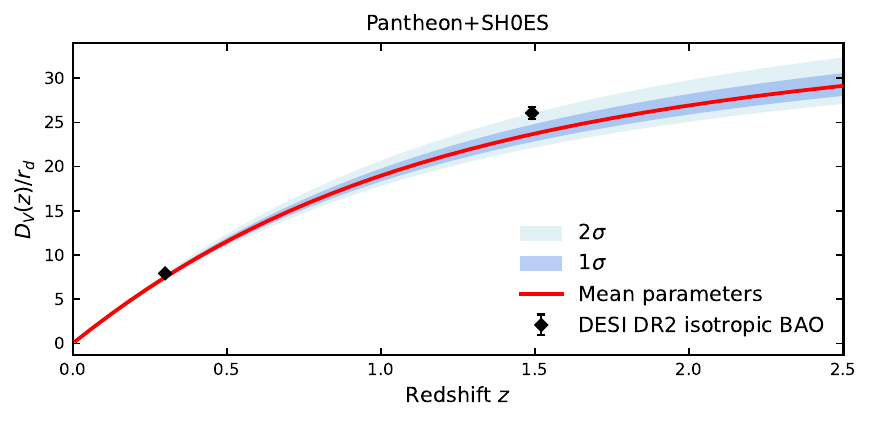}
    \includegraphics[width=0.46\linewidth]{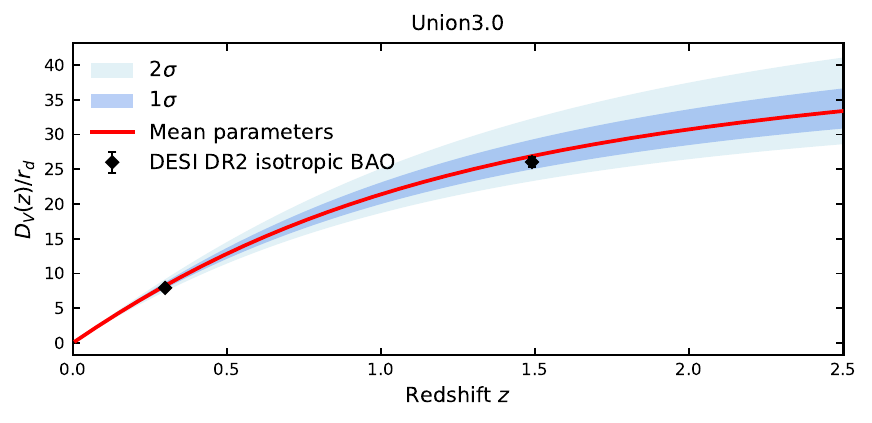}
    \caption{Comparison of the model predictions with DESI DR2 BAO measurements for the four dataset combinations. Red curves show the mean predictions, with shaded $1\sigma$ and $2\sigma$ confidence regions.}
    \label{fig:Desi}
\end{figure}

\begin{figure}
    \centering
    \includegraphics[width=0.48\linewidth]{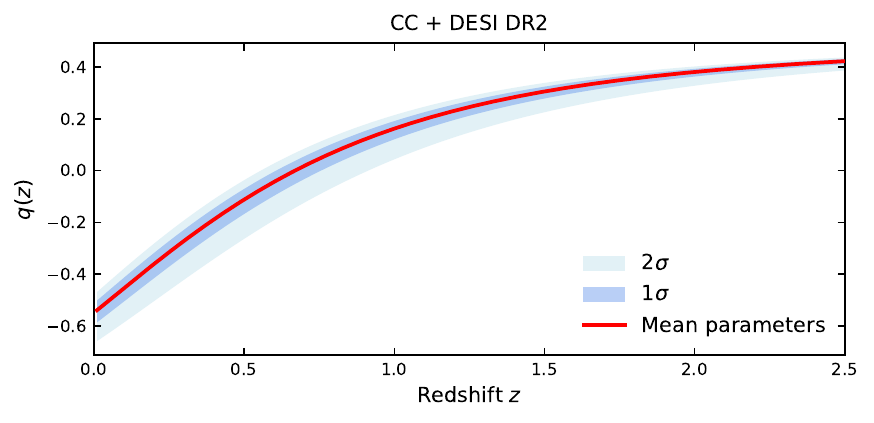}
    \includegraphics[width=0.48\linewidth]{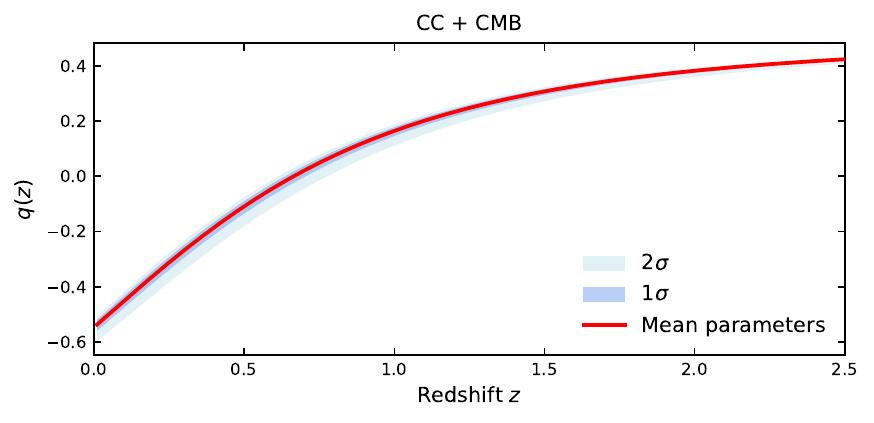}\\
    \includegraphics[width=0.48\linewidth]{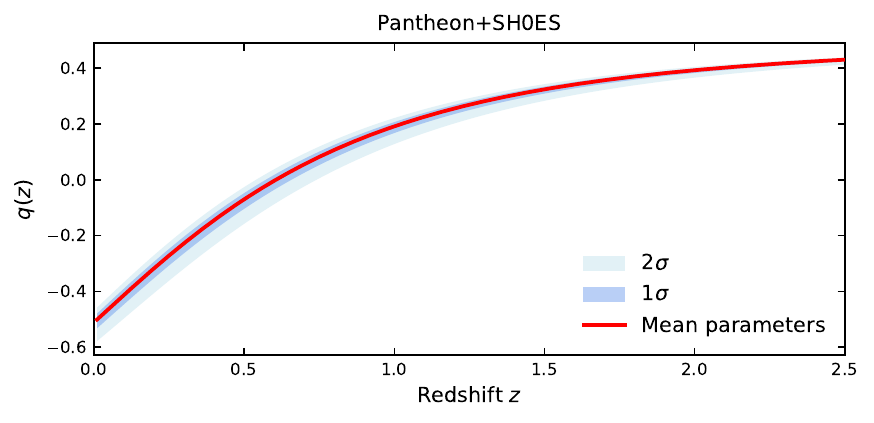}
    \includegraphics[width=0.48\linewidth]{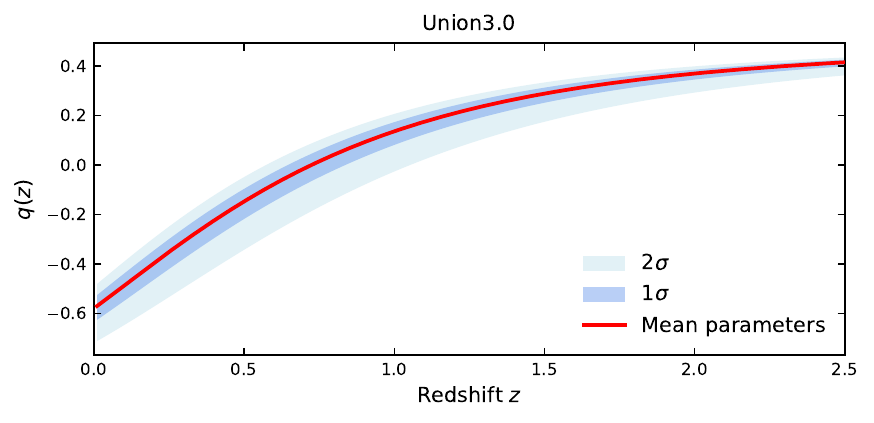}\\
    \includegraphics[width=0.48\linewidth]{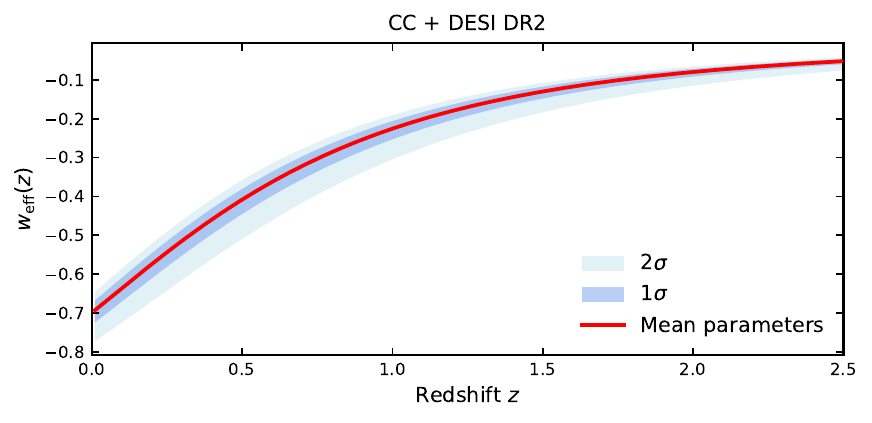}
    \includegraphics[width=0.48\linewidth]{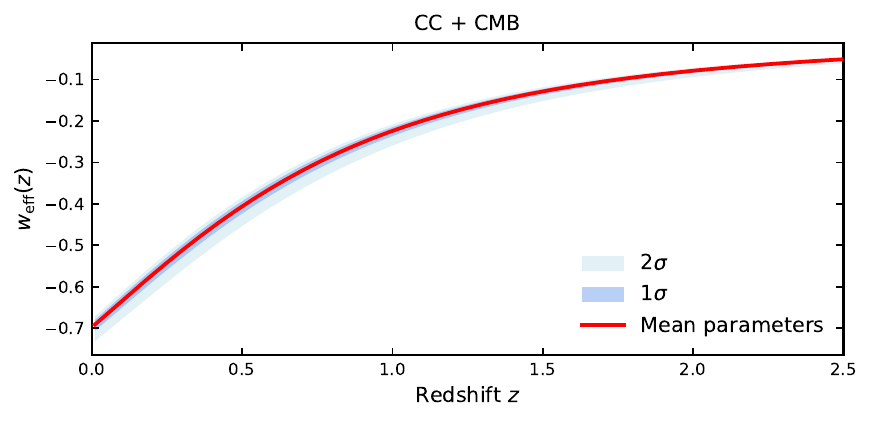}\\
    \includegraphics[width=0.48\linewidth]{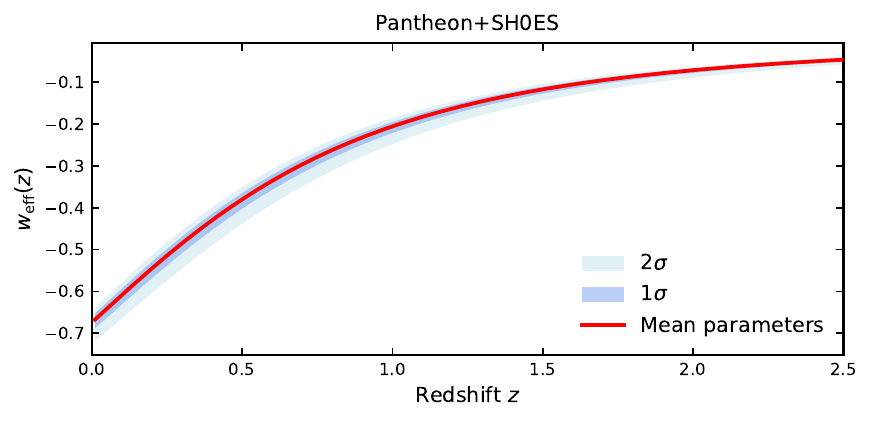}
    \includegraphics[width=0.48\linewidth]{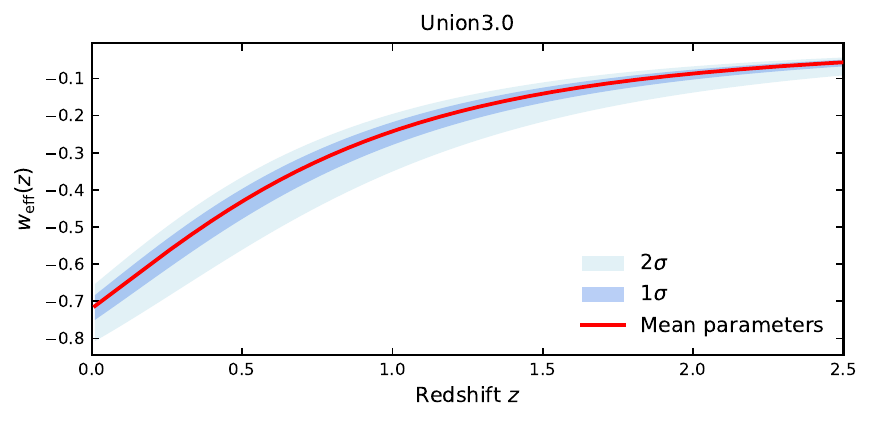}
    \caption{Evolution of the deceleration parameter $q(z)$ (top panels) and effective equation-of-state parameter $w_{\mathrm{eff}}(z)$ (bottom panels) for the four dataset combinations. Red curves represent the mean predictions, with shaded $1\sigma$ and $2\sigma$ confidence regions.}
    \label{fig:qw}
\end{figure}

\begin{figure}
    \centering
    \includegraphics[width=0.4\linewidth]{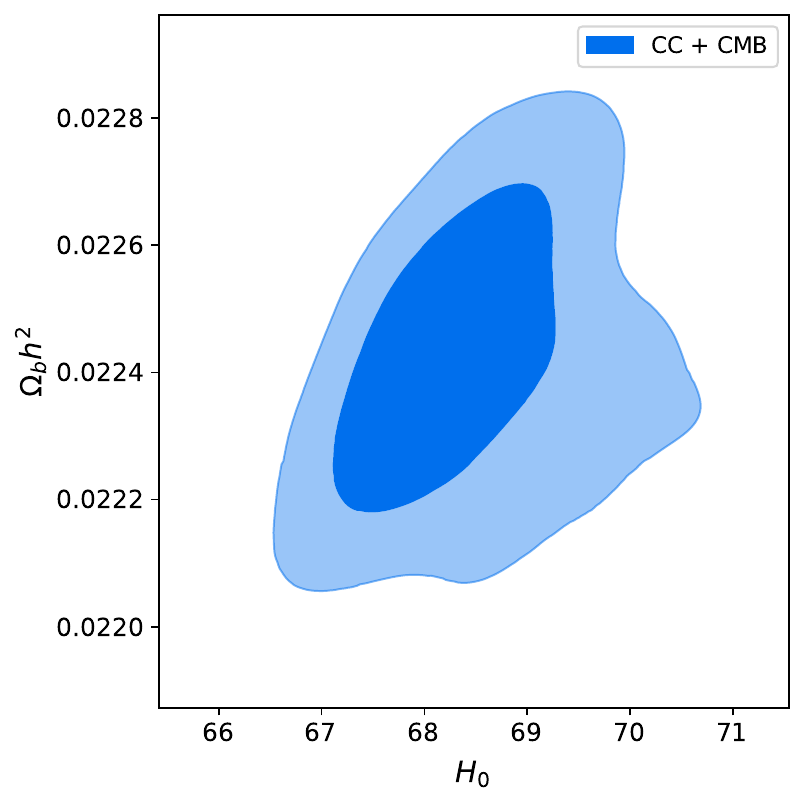}
    \includegraphics[width=0.4\linewidth]{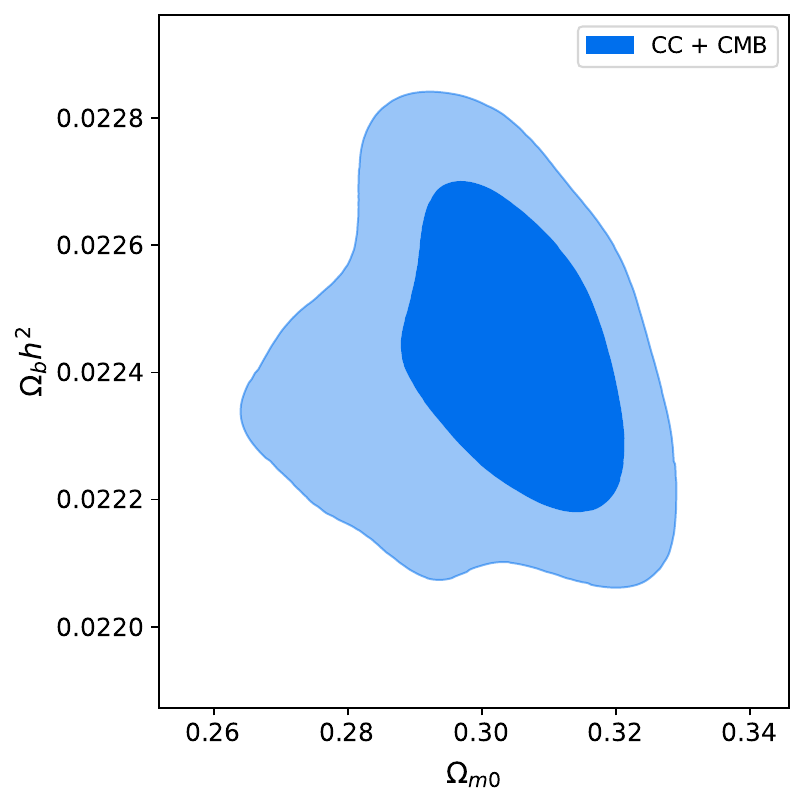}
    \caption{Joint $1\sigma$ and $2\sigma$ confidence contours for $H_0$ and $\Omega_{\mathrm{m}0}$ with the physical baryon density $\omega_b=\Omega_b h^2$ for the CC+CMB dataset combination.}
    \label{fig:Omb}
\end{figure}

\begin{figure}
    \centering
    \includegraphics[width=0.98\linewidth]{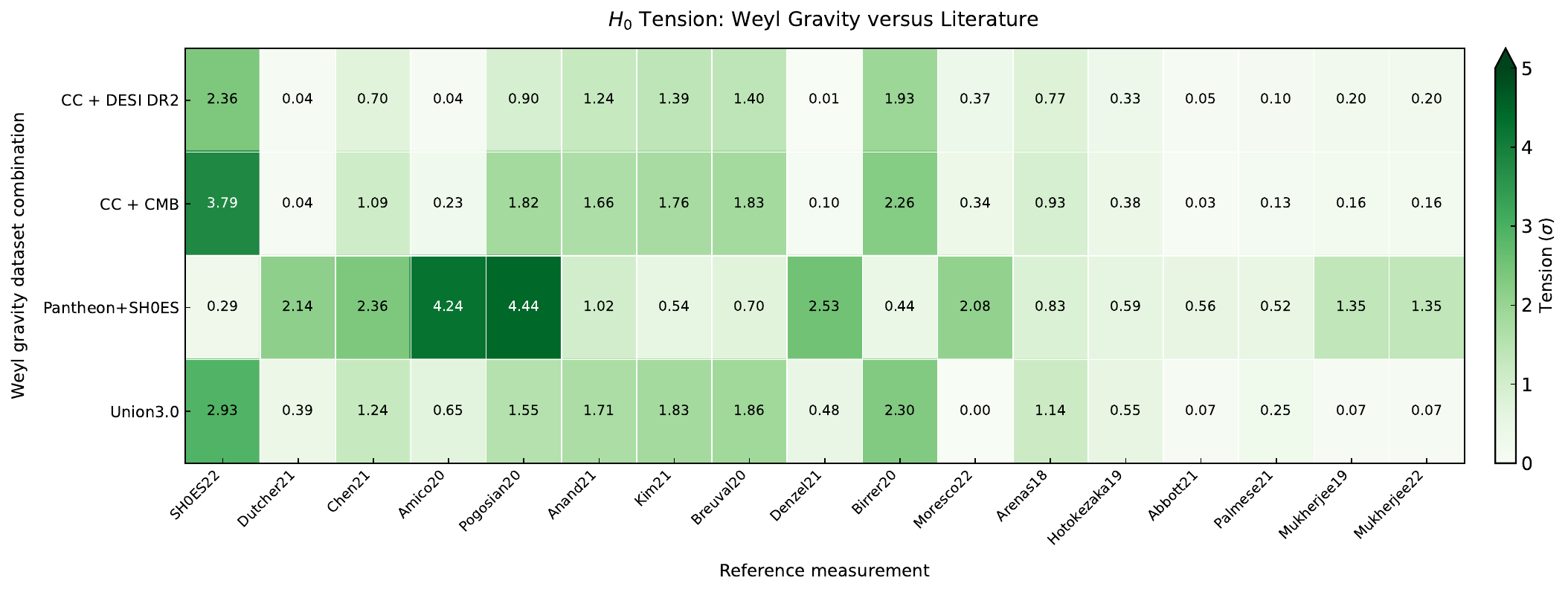}\\
    \includegraphics[width=0.48\linewidth]{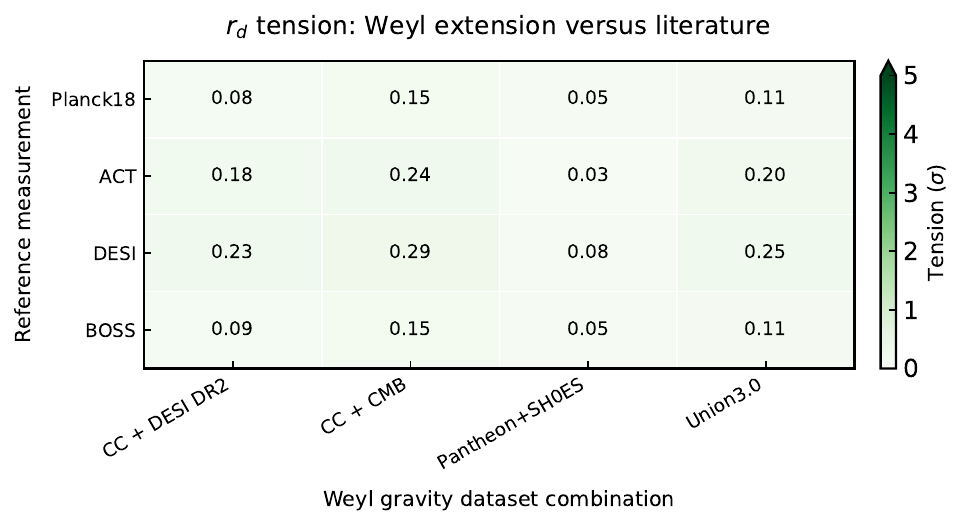}
    \caption{tension}
    \label{fig:tension}
\end{figure}

\section{Results and Discussion}\label{sec: results_discuss}
\begin{table*}[htbp]
\centering
\caption{Posterior constraints on the Weyl gravity model parameters
for different observational dataset combinations. The reported values
are the posterior medians with asymmetric $1\sigma$ uncertainties,
calculated from the 16th, 50th, and 84th percentiles of the flattened
MCMC chains.}
\label{tab:weyl_parameter_constraints}
\begin{tabular}{lccccc}
\hline\hline
Dataset combination
& $\Omega_{\mathrm{m}0}$
& $\alpha$
& $\beta$
& $r_d$
& $\omega_b h^2$ \\
& $\mathrm{km\,s^{-1}\,Mpc^{-1}}$
&
&
&
& $\mathrm{Mpc}$\\
\hline
CC + DESI DR2
& $0.2987^{+0.0231}_{-0.0241}$
& $0.3116^{+1.0389}_{-1.0116}$
& $0.0868^{+0.4333}_{-0.4460}$
& $147.22^{+2.94}_{-2.83}$
& --- \\

CC + CMB
& $0.303^{+0.013}_{-0.0091}$
& $-0.06^{+0.87}_{-1.0}$
& $0.09^{+0.42}_{-0.29}$
& $146.64^{+2.83}_{-3.21}$
& $0.02242^{+0.00016}_{-0.00016}$ \\

Pantheon+SH0ES
& $0.3258^{+0.0144}_{-0.0152}$
& $0.4137^{+0.9373}_{-1.0382}$
& $0.0791^{+0.3574}_{-0.3990}$
& $147.26^{+3.16}_{-3.49}$
& --- \\

Union3.0
& $0.3280^{+0.0191}_{-0.0176}$
& $0.1285^{+1.0432}_{-1.0275}$
& $0.1827^{+0.3217}_{-0.4696}$
& $146.94^{+2.77}_{-3.23}$
& --- \\
\hline\hline
\end{tabular}
\end{table*}

\begin{table*}[htbp]
\centering
\caption{Present-day cosmological parameters and transition redshift for the four observational dataset combinations. The quoted uncertainties represent asymmetric $1\sigma$ bounds.}
\label{tab:cosmological_constraints_all}
\begin{tabular}{lcccc}
\hline
Dataset combination
& $H_0\;[\mathrm{km\,s^{-1}\,Mpc^{-1}}]$
& $w_{\mathrm{eff},0}$
& $q_0$
& $z_t$ \\
\hline
CC+CMB
& $68.364^{+0.683}_{-0.699}$
& $-0.698^{+0.011}_{-0.015}$
& $-0.546^{+0.017}_{-0.022}$
& $0.665^{+0.040}_{-0.029}$ \\

CC+DESI DR2
& $68.560^{+1.571}_{-1.648}$
& $-0.700^{+0.025}_{-0.031}$
& $-0.550^{+0.037}_{-0.046}$
& $0.669^{+0.087}_{-0.063}$ \\

Pantheon+SH0ES
& $73.275^{+0.210}_{-0.204}$
& $-0.6739^{+0.0143}_{-0.0207}$
& $-0.5108^{+0.0214}_{-0.0310}$
& $0.6051^{+0.0517}_{-0.0338}$ \\

CC+Union3.0
& $67.417^{+1.644}_{-1.670}$
& $-0.719^{+0.029}_{-0.037}$
& $-0.578^{+0.044}_{-0.055}$
& $0.723^{+0.113}_{-0.078}$ \\
\hline
\end{tabular}
\end{table*}

In this section, we examine the cosmological implications of the generalized class of Weyl gravity model using four observational dataset combinations: CC+CMB, CC+DESI DR2, Pantheon+SH0ES, and Union3.0. We investigate the reconstructed Hubble expansion history, distance modulus, baryon acoustic oscillation (BAO) observables, deceleration parameter, and effective equation-of-state parameter. We also discuss the constraints on the present-day cosmological parameters and the transition from decelerated to accelerated expansion. The MCMC posterior distributions in Fig.~\ref{fig:contour} illustrate the marginalized constraints and parameter degeneracies for the four observational dataset combinations. The corresponding mean values and $1\sigma$ uncertainties for $H_0$, $\Omega_{\mathrm{m}0}$, $\alpha$, $\beta$, and $r_d$ are summarized in Table~\ref{tab:weyl_parameter_constraints}.

Figure~\ref{fig:H} presents the reconstructed Hubble parameter $H(z)$ for the four observational dataset combinations. The red curves represent the mean reconstructed expansion histories, while the shaded regions indicate the $1\sigma$ and $2\sigma$ confidence intervals. The CC measurements, divided into correlated and uncorrelated data points, are also displayed for comparison. The reconstructed Hubble parameter increases with redshift in all four cases, consistent with the expected expansion history of an evolving Universe. The CC+CMB and CC+DESI DR2 combinations yield similar expansion histories over the plotted redshift range, with the reconstructed curves remaining broadly consistent within their confidence regions. The Pantheon+SH0ES reconstruction exhibits a comparatively higher present-day expansion rate, whereas the Union3.0 reconstruction gives a somewhat lower expansion rate and broader confidence regions at higher redshifts.

The inferred present-day Hubble constant, $H_0$, provides a quantitative comparison between the dataset combinations. As summarized in Table~\ref{tab:weyl_parameter_constraints}, the reconstructed values are approximately $68.36^{+0.68}_{-0.70}$, $68.56^{+1.57}_{-1.65}$, $73.28^{+0.21}_{-0.20}$, and $67.42^{+1.64}_{-1.67}$ km s$^{-1}$ Mpc$^{-1}$ for CC+CMB, CC+DESI DR2, Pantheon+SH0ES, and Union3.0, respectively. These estimates illustrate the sensitivity of the inferred expansion rate to the observational dataset employed. In particular, the higher value associated with Pantheon+SH0ES contrasts with the lower values obtained from the other combinations. However, a quantitative assessment of the Hubble tension requires a comparison with independent measurements, including their uncertainties and covariance.

Figure~\ref{fig:mu} displays the predicted distance modulus $\mu(z)$ for the four dataset combinations, together with the Pantheon+SH0ES and Union3.0 supernova measurements. The red curves correspond to the mean model predictions, and the shaded regions represent the $1\sigma$ and $2\sigma$ confidence intervals. The distance modulus increases monotonically with redshift, reflecting the increasing luminosity distance of cosmological sources. The reconstructed curves follow the observed supernova distance--redshift relation across the plotted range, with the majority of the measurements lying close to the mean predictions and within the corresponding confidence regions. The agreement indicates that the model can reproduce the broad distance--redshift behaviour probed by the supernova observations.

Although the predicted curves are similar at low redshifts, differences become more apparent as the redshift increases, particularly where the uncertainty regions widen. This behaviour illustrates how the different dataset combinations affect the allowed expansion histories and their corresponding luminosity distances. The supernova comparison therefore provides a complementary test of the background cosmological evolution inferred from the Hubble parameter. Nevertheless, visual agreement alone does not establish the statistical preference of one dataset combination or gravitational model over another; such a conclusion requires the corresponding likelihood and model-selection analyses.

Figure~\ref{fig:Desi} compares the model predictions with the DESI DR2 baryon acoustic oscillation measurements for the four observational dataset combinations. The figure displays three BAO observables: the transverse comoving distance relative to the sound horizon, $D_M(z)/r_d$; the radial distance relative to the sound horizon, $D_H(z)/r_d$; and the isotropic volume-averaged distance, $D_V(z)/r_d$. Here, $r_d$ denotes the comoving sound horizon at the baryon drag epoch, and $D_H(z)=c/H(z)$ is the Hubble distance. The red curves represent the mean predictions, while the shaded regions indicate the $1\sigma$ and $2\sigma$ confidence intervals.

The transverse BAO observable, $D_M(z)/r_d$, increases with redshift because the transverse comoving distance accumulates along the line of sight. In contrast, the radial observable, $D_H(z)/r_d$, decreases over the redshift range shown, reflecting the increasing Hubble expansion rate. The isotropic observable, $D_V(z)/r_d$, also increases with redshift and combines information from the transverse and radial distance scales. These complementary observables probe different aspects of the cosmological expansion and provide a consistency test of the reconstructed background evolution.

Across the four panels associated with each observable, the mean predictions broadly follow the DESI DR2 measurements, although the widths of the confidence regions differ among the dataset combinations. The agreement between the reconstructed curves and the BAO data indicates that the model can reproduce the principal distance trends probed by DESI DR2 within the uncertainties shown. Differences in the allowed regions reflect the influence of the accompanying observational data on the inferred cosmological parameters.

The combined BAO observables are particularly useful because they constrain both transverse and radial distance scales rather than relying exclusively on the expansion rate or luminosity distance. Their inclusion therefore provides an important complementary test of the generalized Weyl gravity model. A more definitive assessment of the goodness of fit, however, must be based on the BAO likelihood, including the appropriate covariance matrices and sound-horizon treatment, rather than visual agreement alone.

Figure~\ref{fig:qw} shows the redshift evolution of the deceleration parameter $q(z)$ and the effective equation-of-state parameter $w_{\mathrm{eff}}(z)$ for the four dataset combinations. The red curves denote the mean reconstructed histories, and the shaded regions represent the $1\sigma$ and $2\sigma$ confidence intervals. The corresponding present-day estimates and transition redshifts are summarized in Table~\ref{tab:cosmological_constraints_all}.

The deceleration parameter is defined as
\begin{equation}
q(z)=-1-\frac{\dot{H}}{H^2},
\end{equation}
where $H$ is the Hubble parameter and the overdot denotes differentiation with respect to cosmic time. A positive value of $q(z)$ corresponds to decelerated expansion, whereas a negative value indicates accelerated expansion. The reconstructed curves show that $q(z)$ evolves from negative values at low redshifts to positive values at higher redshifts. This behaviour indicates a transition from the present accelerated phase to an earlier decelerating phase.

The present-day values listed in Table~\ref{tab:cosmological_constraints_all} are approximately $q_0=-0.546^{+0.017}_{-0.022}$ for CC+CMB, $q_0=-0.550^{+0.037}_{-0.046}$ for CC+DESI DR2, $q_0=-0.511^{+0.021}_{-0.031}$ for Pantheon+SH0ES, and $q_0=-0.578^{+0.044}_{-0.055}$ for Union3.0. All four estimates are negative, indicating accelerated expansion at the present epoch. The Union3.0 combination favours a more negative central value of $q_0$, whereas Pantheon+SH0ES yields a value closer to zero. These differences illustrate the dataset dependence of the inferred strength of the present acceleration.

The transition redshift $z_t$, defined by $q(z_t)=0$, marks the change from decelerated to accelerated expansion. The estimated values are $z_t=0.665^{+0.040}_{-0.029}$ for CC+CMB, $z_t=0.669^{+0.087}_{-0.063}$ for CC+DESI DR2, $z_t=0.605^{+0.052}_{-0.034}$ for Pantheon+SH0ES, and $z_t=0.723^{+0.113}_{-0.078}$ for Union3.0. Thus, the central estimates place the transition at redshifts between approximately $0.61$ and $0.72$. The transition occurs at a somewhat lower redshift for Pantheon+SH0ES and at a higher redshift for Union3.0. The uncertainties should be considered when interpreting these differences, particularly for the combinations with broader confidence intervals.

The effective equation-of-state parameter provides another description of the background expansion. Its reconstructed evolution, shown in the lower panels of Fig.~\ref{fig:qw}, is negative at low redshifts and increases towards less negative values at higher redshifts. The present-day estimates are $w_{\mathrm{eff},0}=-0.698^{+0.011}_{-0.015}$ for CC+CMB, $-0.700^{+0.025}_{-0.031}$ for CC+DESI DR2, $-0.674^{+0.014}_{-0.021}$ for Pantheon+SH0ES, and $-0.719^{+0.029}_{-0.037}$ for Union3.0. These values indicate a negative effective pressure contribution at the present epoch, consistent with the accelerated expansion inferred from $q_0<0$.

Among the four combinations, CC+DESI DR2 and CC+CMB yield similar central values of $w_{\mathrm{eff},0}$, while Pantheon+SH0ES gives a less negative value and Union3.0 a more negative value. The evolution towards less negative values at higher redshifts indicates that the effective background behaviour changes over cosmic time. The physical interpretation of $w_{\mathrm{eff}}$ depends on its precise definition in the adopted Weyl gravity formulation; it should not automatically be identified with the equation of state of a fundamental dark-energy fluid.

Taken together, the reconstructed $q(z)$ and $w_{\mathrm{eff}}(z)$ histories provide complementary descriptions of the expansion dynamics. The negative present-day deceleration parameters and the transition redshifts indicate late-time acceleration, while the redshift dependence of the effective equation of state reflects the changing background dynamics. The differences among the dataset combinations demonstrate that the inferred present-day acceleration and transition epoch depend on the observational information used.

The joint confidence contours for the CC+CMB dataset combination are presented in Fig.~\ref{fig:Omb}. The contours illustrate the allowed parameter combinations involving the Hubble constant $H_0$, the present-day matter density parameter $\Omega_{\mathrm{m}0}$, and the physical baryon density $\omega_b\equiv\Omega_b h^2$, where $h=H_0/(100\,\mathrm{km\,s^{-1}\,Mpc^{-1}})$. The inner and outer shaded regions represent the $1\sigma$ and $2\sigma$ joint confidence regions, respectively.

The elongated shapes of the contours indicate correlations between the parameters. In the left panel, the allowed values of $H_0$ vary with the physical baryon density $\omega_b$, demonstrating that these parameters are not independently constrained by the combined observations. The right panel similarly reveals a correlation between $\Omega_{\mathrm{m}0}$ and $\omega_b$. These degeneracies are important when interpreting the marginalized constraints because changes in one parameter can be partially compensated by changes in another while preserving an acceptable fit to the observations.

Figure~\ref{fig:tension} compares the statistical tensions between the Weyl gravity constraints and reference measurements of the Hubble constant $H_0$ and the sound horizon at the baryon drag epoch, $r_d$. The upper panel shows that the level of tension in $H_0$ depends strongly on the adopted dataset combination and reference measurement. For the CC+DESI DR2 and CC+CMB combinations, the largest tensions occur with SH0ES, reaching $2.36\sigma$ and $3.79\sigma$, respectively. The Pantheon+SH0ES combination exhibits stronger discrepancies with several reference measurements, most notably Pogosian20 ($4.44\sigma$) and Armitage20 ($4.24\sigma$), while the Union3.0 combination shows its largest tension with SH0ES ($2.93\sigma$). By contrast, the lower panel indicates consistently small discrepancies in $r_d$, with all reported tensions below $0.30\sigma$ across the four Weyl gravity dataset combinations and the Planck18, ACT, DESI, and BOSS reference measurements. In particular, the maximum $r_d$ tension is $0.29\sigma$ for the CC+CMB combination relative to DESI. These results indicate that, for the values shown, the principal differences between the Weyl gravity constraints and the reference measurements arise in the inferred Hubble constant rather than in the sound horizon scale. The comparison also highlights the dependence of the $H_0$ tension on the choice of datasets and reference measurement; therefore, the results should be interpreted as dataset-dependent discrepancies rather than as evidence of a uniform tension across all measurements.

\subsection{Model comparison}
\label{subsec:model_comparison}

We compare the proposed Weyl gravity model with a restricted version
of the model considered in Refs.~\cite{Kouniatalis:2024gnr,Sudharani:2025lxo} and the standard
$\Lambda$CDM cosmology using the Akaike information criterion (AIC)
and Bayesian information criterion (BIC). These three scenarios
represent different levels of freedom in describing the background
cosmological evolution. Our model corresponds to the full Weyl
gravity scenario, in which the parameters $\alpha$ and $\beta$ are
allowed to vary alongside $H_0$, $\Omega_{m0}$, and $r_d$. Its
parameter set is
\begin{equation}
\boldsymbol{\theta}_{\mathrm{W}}
=
\left\{H_0,\Omega_{m0},\alpha,\beta,r_d\right\},
\end{equation}
giving five fitted parameters for the CC + DESI DR2,
Pantheon+SH0ES, and Union3.0 analyses. For the CC + CMB
combination, the parameter count increases to six when the baryon
density parameter $\Omega_bh^2$ is also varied. The additional
parameters provide greater flexibility in the expansion history
and allow the model to explore departures from the standard
cosmological evolution through the Weyl gravity sector.

The second scenario, denoted as Model [Ref.\cite{Kouniatalis:2024gnr,Sudharani:2025lxo}], represents a
restricted version of Weyl gravity obtained by imposing
$\alpha=0$. Its parameter set is
\begin{equation}
\boldsymbol{\theta}_{\mathrm{R}}
=
\left\{H_0,\Omega_{m0},\beta,r_d\right\}.
\end{equation}
This restriction reduces the number of fitted parameters by one
while retaining the contribution controlled by $\beta$. Comparing
the restricted and full scenarios allows us to investigate whether
the additional freedom associated with $\alpha$ improves the
description of the observations. The standard $\Lambda$CDM model
is included as the reference cosmology, with
\begin{equation}
\boldsymbol{\theta}_{\Lambda\mathrm{CDM}}
=
\left\{H_0,\Omega_{m0},r_d\right\},
\end{equation}
where $\alpha=\beta=0$. Thus, the baseline parameter counts for
the full Weyl, restricted Weyl, and $\Lambda$CDM models are five,
four, and three, respectively. For the CC + CMB combination,
these counts become six, five, and four when $\Omega_bh^2$ is
varied.

For a likelihood whose parameter-dependent contribution can be
expressed through a chi-square statistic, the Akaike information
criterion and Bayesian information criterion are calculated as
\begin{equation}
\mathrm{AIC}=\chi^2_{\min}+2d,
\label{eq:aic}
\end{equation}
and
\begin{equation}
\mathrm{BIC}=\chi^2_{\min}+d\ln N,
\label{eq:bic}
\end{equation}
where $\chi^2_{\min}$ denotes the minimum chi-square, $d$ is the
number of fitted parameters, and $N$ is the number of entries in
the observational data vector. These expressions assume a
consistent likelihood treatment across the models and that
common likelihood-normalization terms can be omitted. The
differences relative to the minimum criterion value for each
observational combination are defined as
\begin{equation}
\Delta\mathrm{AIC}_i
=
\mathrm{AIC}_i-\mathrm{AIC}_{\min},
\label{eq:delta_aic}
\end{equation}
and
\begin{equation}
\Delta\mathrm{BIC}_i
=
\mathrm{BIC}_i-\mathrm{BIC}_{\min}.
\label{eq:delta_bic}
\end{equation}
Smaller values indicate a more favorable balance between goodness
of fit and model complexity under the corresponding criterion.

The two criteria penalize additional model parameters differently.
AIC introduces a penalty of $2d$, whereas BIC introduces a penalty
of $d\ln N$. Since $\ln N$ exceeds two for the data-vector sizes
considered here, BIC generally imposes a stronger penalty on
additional parameters. Consequently, an extended gravitational
model can achieve a substantial improvement in the minimum
chi-square and remain competitive under AIC, while still receiving
less support under BIC. This distinction is particularly relevant
when comparing the flexibility of modified gravity models with
the simpler $\Lambda$CDM description. The information criteria
therefore provide complementary assessments of the trade-off
between goodness of fit and model complexity.

For the CC + DESI DR2 combination, the minimum chi-square values
listed in Table~\ref{tab:model_comparison} are $27.164$, $28.927$,
and $29.246$ for the full Weyl, restricted Weyl, and $\Lambda$CDM
models, respectively. The full Weyl model therefore achieves the
lowest chi-square among the three scenarios, indicating that its
additional freedom can improve the best-fit description of this
observational combination. Its AIC difference is
$\Delta\mathrm{AIC}=1.918$, placing it within two units of the
minimum-AIC model. The restricted Weyl model is also competitive,
with $\Delta\mathrm{AIC}=1.681$. These results indicate that the
Weyl gravity scenarios provide comparatively good fits to the
CC + DESI DR2 data, although the additional parameters do not
produce an overall preference over $\Lambda$CDM under AIC. The
corresponding BIC differences are $5.575$ for the full model and
$3.510$ for the restricted model, reflecting the stronger penalty
associated with additional parameters under this criterion.

For the CC + CMB combination, the full Weyl model gives a minimum
chi-square of $32.023$, compared with $34.286$ for the restricted
model and $33.284$ for $\Lambda$CDM. Thus, among the values listed,
the full Weyl scenario provides the lowest chi-square, while the
restricted model gives a comparatively poorer fit. The AIC
difference for the full model is $\Delta\mathrm{AIC}=2.739$,
whereas the restricted model has $\Delta\mathrm{AIC}=3.002$.
The BIC differences are $5.906$ and $4.586$, respectively.
Although neither Weyl scenario is preferred by these information
criteria, the lower minimum chi-square of the full model suggests
that allowing both $\alpha$ and $\beta$ to vary can improve the
best-fit description relative to the restricted scenario. The
comparison illustrates that the gain in goodness of fit must be
considered together with the additional parameter penalty when
assessing the statistical performance of an extended gravitational
model.

For Pantheon+SH0ES, the full Weyl model yields a minimum chi-square
of $1633.124$, compared with $1636.018$ for the restricted Weyl
model and $1635.638$ for $\Lambda$CDM. The full model therefore
provides the lowest chi-square among the three listed scenarios.
Its AIC difference is $\Delta\mathrm{AIC}=1.486$, indicating that
it remains within two units of the minimum-AIC model. This is one
of the most competitive AIC results for the full Weyl scenario
among the four observational combinations considered. By
contrast, the restricted model has $\Delta\mathrm{AIC}=2.380$.
The BIC differences are larger, reaching $12.363$ for the full
Weyl model and $7.819$ for the restricted model. The stronger
penalty arises from the large data-vector dimension used in this
comparison. Thus, the supernova results illustrate both the
potential improvement in the best-fit description offered by the
full Weyl model and the sensitivity of the overall model ranking
to the criterion used to penalize additional parameters. For Union3.0, the listed minimum chi-square values are $21.047$,
$23.286$, and $22.293$ for the full Weyl, restricted Weyl, and
$\Lambda$CDM models, respectively. The full Weyl model again
provides the lowest chi-square among the three scenarios. Its
AIC difference is $\Delta\mathrm{AIC}=2.754$, while the
restricted model gives $\Delta\mathrm{AIC}=2.993$. The
corresponding BIC differences are $4.936$ and $4.084$.
Although the information criteria favor $\Lambda$CDM for this
combination, the full Weyl model achieves a better minimum
chi-square than the reference cosmology. This result further
illustrates the distinction between improving the best-fit
description and obtaining a model-selection preference after
accounting for parameter complexity.

Taken together, the listed results show that the full Weyl gravity
model achieves the lowest minimum chi-square among the three
scenarios for all four observational combinations. Its AIC
differences are also below two for CC + DESI DR2 and
Pantheon+SH0ES, indicating comparatively competitive performance
under this criterion for these datasets. For CC + CMB and Union3.0,
the AIC differences are somewhat larger, while BIC favors
$\Lambda$CDM across all four combinations. These findings suggest
that the additional degrees of freedom in the full Weyl model can
improve the best-fit description of the background observations,
although the statistical benefit is not sufficient to overcome
the complexity penalty in every case. The results therefore
provide motivation for further investigating the model rather
than establishing a general statistical preference over
$\Lambda$CDM. From a physical perspective, the comparison tests whether the
additional freedom associated with $\alpha$ and $\beta$ is
useful in describing the observed cosmological expansion history.
The lower minimum chi-square values listed for the full Weyl
scenario indicate that its more flexible background description
can accommodate the considered data more closely. However, the
information criteria show that the improvement must be weighed
against the additional parameters required by the theory.
Accordingly, the present comparison supports the potential of
Weyl gravity as an alternative framework for describing the
background evolution, while not establishing that it is
statistically preferred over the standard cosmological model.
The comparatively small AIC differences for CC + DESI DR2 and
Pantheon+SH0ES are particularly relevant in identifying
observational combinations for which the full model remains
competitive.

%Overall, the model comparison provides a quantitative assessment of the trade-off between fit quality and parameter economy in the Weyl gravity framework. If the reported chi-square values are confirmed, $\Lambda$CDM is preferred by both AIC and BIC for all four observational combinations, while the restricted Weyl model remains relatively competitive for CC + DESI DR2 under AIC. The full Weyl model's lower chi-square for CC + DESI DR2 and Union3.0 does not, in the present comparison, translate into a preference after accounting for its additional parameters. These results suggest that the current background-level data considered here do not require the full parameter freedom of the proposed Weyl gravity model. They do not, however, rule out the theory as a whole; instead, they motivate further investigation of whether the additional degrees of freedom yield distinctive and observationally testable signatures in other cosmological probes.

\begin{table*}[htbp]
\centering
\caption{Illustrative comparison of the minimum chi-square,
Akaike information criterion (AIC), and Bayesian information
criterion (BIC) for our model, Model [Ref. \cite{Kouniatalis:2024gnr,Sudharani:2025lxo}], and
$\Lambda$CDM. Here, $N$ denotes the number of data-vector
entries and $d$ is the number of fitted parameters.
The differences $\Delta\mathrm{AIC}$ and $\Delta\mathrm{BIC}$
are calculated relative to the minimum value for each data
combination. The numerical values are illustrative only.}
\label{tab:model_comparison}
\begin{tabular}{llccccccc}
\hline\hline
Data combination & Model
& $\chi^2_{\min}$ & $N$ & $d$
& AIC & $\Delta\mathrm{AIC}$
& BIC & $\Delta\mathrm{BIC}$ \\
\hline
\multirow{3}{*}{CC + DESI DR2}
& Our Model         & 27.164 & 46 & 5 & 37.164 & 1.918 & 46.307 & 5.575 \\
& Model [Ref. \cite{Kouniatalis:2024gnr,Sudharani:2025lxo}] & 28.927 & 46 & 4 & 36.927 & 1.681 & 44.242 & 3.510 \\
& $\Lambda$CDM      & 29.246 & 46 & 3 & 35.246 & 0.000 & 40.732 & 0.000 \\
\hline
\multirow{3}{*}{CC + CMB}
& Our Model         & 32.023 & 36 & 6 & 44.023 & 2.739 & 53.524 & 5.906 \\
& Model [Ref. \cite{Kouniatalis:2024gnr,Sudharani:2025lxo}] & 34.286 & 36 & 5 & 44.286 & 3.002 & 52.204 & 4.586 \\
& $\Lambda$CDM      & 33.284 & 36 & 4 & 41.284 & 0.000 & 47.618 & 0.000 \\
\hline
\multirow{3}{*}{Pantheon+SH0ES}
& Our Model         & 1633.124 & 1701 & 5 & 1643.124 & 1.486 & 1670.316 & 12.363 \\
& Model [Ref. \cite{Kouniatalis:2024gnr,Sudharani:2025lxo}] & 1636.018 & 1701 & 4 & 1644.018 & 2.380 & 1665.772 & 7.819 \\
& $\Lambda$CDM      & 1635.638 & 1701 & 3 & 1641.638 & 0.000 & 1657.953 & 0.000 \\
\hline
\multirow{3}{*}{Union3.0}
& Our Model         & 21.047 & 22 & 5 & 31.047 & 2.754 & 36.502 & 4.936 \\
& Model [Ref. \cite{Kouniatalis:2024gnr,Sudharani:2025lxo}] & 23.286 & 22 & 4 & 31.286 & 2.993 & 35.650 & 4.084 \\
& $\Lambda$CDM      & 22.293 & 22 & 3 & 28.293 & 0.000 & 31.566 & 0.000 \\
\hline\hline
\end{tabular}
\end{table*}

\section{Concluding Remarks}
\label{sec:conclusion}

In this work, we investigated the cosmological viability of a generalized class of Weyl gravity model characterized by $f(A)=\gamma+\alpha A$ and $h(A)=\beta/A$. By combining the background field equations with observational constraints from CC, DESI DR2 BAO, Pantheon+SH0ES, Union3.0, and CMB data, we examined the model's ability to describe the observed expansion history and its implications for cosmological parameter estimation.

An important outcome of the analysis is that the generalized Weyl gravity prescription admits an effective description of the background expansion in terms of a reduced combination of its parameters. This degeneracy limits the independent determination of the underlying gravitational parameters using background expansion data alone. Consequently, the observational constraints should be interpreted in terms of the combinations that directly govern the expansion history, rather than as independent measurements of every model parameter.

The reconstructed cosmological histories consistently indicate late-time accelerated expansion, although the inferred present-day parameters and transition redshift vary with the observational dataset. The differences in the inferred Hubble constant also highlight the sensitivity of cosmological conclusions to the adopted data combination. However, a higher inferred value of $H_0$ from a particular dataset does not, by itself, establish that the model resolves the Hubble tension. Such a claim requires a statistically consistent comparison with independent measurements and their uncertainties.

The model-selection analysis provides a further assessment of the additional freedom introduced by the generalized Weyl sector. Although the full Weyl model yields the lowest minimum $\chi^2$ among the three models considered for each of the four observational combinations, this improvement does not translate into a consistent preference under information criteria. The AIC results indicate competitive performance for selected combinations, particularly CC+DESI DR2 and Pantheon+SH0ES, whereas the BIC comparisons favor $\Lambda$CDM across the combinations considered. This distinction emphasizes that a better best-fit likelihood is not sufficient to justify additional model parameters when their statistical cost is taken into account.

In all, the results establish that the proposed generalized Weyl gravity model can provide a viable description of the background expansion over the observational ranges examined, but the present analysis does not demonstrate a general statistical advantage over $\Lambda$CDM. Further progress will require testing the model beyond background cosmology, particularly through linear perturbations, structure growth, and additional independent cosmological observables. Such investigations could determine whether the additional degrees of freedom produce distinctive signatures capable of breaking the background parameter degeneracies and providing a stronger test of the underlying gravitational framework.

A promising direction for future research is to investigate whether generalized class of Weyl gravity can provide a unified explanation of the late-time cosmic acceleration, the growth of large-scale structures, and the persistent discrepancies between early- and late-Universe measurements of the Hubble constant. Extending the present background analysis to cosmological perturbations would enable tests using redshift-space distortions, weak gravitational lensing, and galaxy clustering, potentially revealing distinctive signatures beyond those accessible through expansion data alone. Furthermore, exploring more general functional forms of $f(A)$ and $h(A)$, together with a consistent treatment of early-Universe physics and updated cosmological observations, could help break the parameter degeneracies identified in this work. Ultimately, combining precision cosmological data with theoretical consistency conditions and rigorous Bayesian model selection may establish whether Weyl-vector interactions offer genuinely new physics beyond $\Lambda$CDM and provide a testable framework for understanding the fundamental origin of cosmic acceleration.

\textbf{Data availability} 
There are no new data associated with this article.

\textbf{Competing interests:} 
The authors declares no competing interests.

\textbf{Acknowledgment}
   This research was supported by the Postdoctoral Research Fellowship Awards, Universiti Malaya. The authors gratefully acknowledge the Data-Intensive Computing Centre (DICC), Universiti Malaya for providing the high-performance computing resources and technical support that facilitated the completion of this research.

\nocite{}

\bibliographystyle{unsrt} 
\bibliography{main}
\end{document}